%% file: main.tex
\documentclass[a4paper,UKenglish,thm-restate]{lipics-v2021}

\input{extras/macros}

\input{extras/metadata}

\begin{document}
	
	\maketitle

	\input{extras/abstract}

	\section{Introduction}\label{sec:introduction}
	
	\input{sections/intro}

	\section{Preliminaries}\label{sec:preliminaries}
	
	\input{sections/preliminaries}

	\section{Set-Circuits for Factorised Representations}\label{sec:set-circuits}
	
	\input{sections/set-circuits}

	\section{Algorithmic Problems over Set-Circuits}\label{sec:problems}
	
	\input{sections/problems}

	\section{Classes of Set-Circuits}\label{sec:classes}
	
	\input{sections/classes_new}

	\section{On the Separation of Classes of Set-Circuits}\label{sec:separation}
	
	\input{sections/separation_new}

	\section{Future work}\label{sec:conclusions}
	
	\input{sections/concl}

	\bibliographystyle{plainurl}
	\bibliography{extras/biblio}
	
	\appendix
	
	\newpage

	\section{From Semigroupoids to Semigroups and Vice Versa} \label{ap:semigroupoid-to-semigroup}

	\input{appendix/app-set-circuits.tex}

	\section{Proofs from Section~\ref{sec:problems}} \label{ap:problems}
	
	\input{appendix/app-problems}

	\section{Proofs from Section~\ref{sec:classes}} \label{ap:classes}
	
	\input{appendix/app-classes}

	\section{Proofs from Section~\ref{sec:separation}} \label{ap:separation}
	
	\input{appendix/app-succinctness}

\end{document}

%% file: extras/macros.tex
\usepackage[utf8]{inputenc}
\usepackage{xspace}
\usepackage{algorithm}
\usepackage[noend]{algpseudocode}
\usepackage{amsmath}
\usepackage{amsthm}
\usepackage{thmtools}
\usepackage{amsfonts}
\usepackage{mathtools}
\usepackage{textcomp}
\usepackage{stmaryrd}
\usepackage{varwidth}
\usepackage{graphicx}
\usepackage{mathrsfs}
\usepackage{tabularx}

\usepackage{tikz}
\usetikzlibrary{automata,graphs,positioning,chains,arrows,snakes,decorations.pathmorphing,shapes.geometric}

\usepackage{xstring}

\usepackage
[disable]
{todonotes}

\newcommand{\cM}{\mathcal{M}}
\newcommand{\cG}{\mathcal{G}}

\newcommand{\bbN}{\mathbb{N}}

\newcommand{\bbZ}{\mathbb{Z}}

\newcommand{\bleft}{\{\!\!\{}
\newcommand{\bright}{\}\!\!\}}

\newcommand{\bag}[1]{\bleft #1 \bright}
\newcommand{\allsets}[1]{\mathcal{P}(#1)}
\newcommand{\allbags}[1]{\mathcal{P}_{\operatorname{bags}}(#1)}
\newcommand{\cupbag}{\cup_b}
\newcommand{\bigcupbag}{\mathop{\bigcup\nolimits_{b}}}
\newcommand{\setU}{\mathcal{U}}

\newcommand{\set}[1]{\left\{ #1 \right\}}
\newcommand{\setcond}[2]{\left\{ #1 \, \middle| \, #2 \right\}}

\newcommand{\bA}{\mathbf{A}}

\newcommand{\bD}{\mathbf{D}}

\newcommand{\Mp}[2]{\mathcal{M}_{#1 \rightarrow #2}}
\newcommand{\N}{\mathbb{N}}
\newcommand{\U}{\mathcal{U}}

\newcommand{\dom}{\mathsf{dom}}
\newcommand{\cert}{\mathsf{cert}}
\newcommand{\var}{\mathsf{var}}

\newcommand{\gen}[1]{\langle #1 \rangle}

\newcommand{\dDNNF}{\textsf{d-DNNF}}

\newcommand{\CNF}{\textsf{CNF}}

\newcommand{\NNF}{\textsf{NNF}}
\newcommand{\DNNF}{\textsf{DNNF}}

\newcommand{\NP}{\textsf{NP}}

\newcommand{\poly}{\mathsf{poly}}

\newcommand{\ctc}{$\{\cup,\times\}$-circuit}

\newcommand{\NonEmptyness}{\problemname{NonEmptyness}}
\newcommand{\Membership}{\problemname{Membership}}
\newcommand{\Counting}{\problemname{Counting}}
\newcommand{\Enumeration}{\problemname{Enumeration}}

\makeatletter
\renewcommand\paragraph{\@startsection{paragraph}{4}{\parindent}%
  {-.5\baselineskip \@plus -2\p@ \@minus -.2\p@}%
  {-3.5\p@}%
  {\lipicsparfont}}
\newcommand\lipicsparfont[1]{\normalfont\itshape #1\@addpunct.}
\renewcommand\subsubsection{\@startsection{subsubsection}{3}{\z@}%
  {-.5\baselineskip \@plus -2\p@ \@minus -.2\p@}%
  {-3.5\p@}%
  {\lipicssubsubfont}}
\newcommand\lipicssubsubfont[1]{\normalfont\sffamily\itshape #1\@addpunct.}
\makeatother

\newcommand{\problemname}[1]{\textsc{#1}}

\newcommand{\problem}[3]{%
  \par\addvspace{.5\baselineskip}
  \noindent
  \begin{center}
  \fbox{
  \begin{minipage}{0.85\linewidth}
  \begin{tabularx}{0.95\textwidth}{@{\hspace{\parindent}} l X}
    \multicolumn{2}{@{\hspace{\parindent}}l}{\problemname{#1}} \\%
    \textbf{Input:} & #2 \\%
    \textbf{Problem:} & #3%
  \end{tabularx}
  \end{minipage}
}
\end{center}
  \par\addvspace{.5\baselineskip}
}

\newcommand{\problemx}[3]{
\begin{tabular}[t]{|l p{4.1cm}|}
	\hline \multicolumn{2}{|l|}{\problemname{#1}} \\
	\textbf{Input:} & #2 \\
	\textbf{Problem:} & #3 \\ \hline
\end{tabular}
}

\renewcommand{\operatorname}[1]{\mathsf{#1}}

\algrenewcommand\algorithmicindent{1.3em}%
\algnewcommand\algorithmicforeach{\textbf{for each}}
\algdef{S}[FOR]{ForEach}[1]{\algorithmicforeach\ #1\ \algorithmicdo}

%% file: extras/metadata.tex
\title{Set-Circuits: A Unifying Perspective on Factorised Representations}

\author{Cristian Riveros}{Pontificia Universidad Católica de Chile}{cristian.riveros@uc.cl}{}{}
\author{Harry Vinall-Smeeth}{RWTH Aachen University, Germany}{vinall-smeeth@lics.rwth-aachen.de}{https://orcid.org/0000-0003-2422-9435}{}

\authorrunning{Cristian Riveros and Harry Vinall-Smeeth}
\Copyright{Cristian Riveros and Harry Vinall-Smeeth}

\ccsdesc[500]{Theory of computation~Database theory}
\ccsdesc[500]{Theory of computation~Data structures design and analysis}

\keywords{Factorised Representations, Circuits, Factorised Databases, Enumeration}

\funding{\emph{Harry Vinall-Smeeth}: Funded by the European Union (ERC, SymSim, 101054974). Views and opinions expressed are those of the author(s) and do not necessarily reflect those of the European Union or the ERC. Neither the European Union nor the granting authority can be held responsible for them.}

\hideLIPIcs

\nolinenumbers

%% file: extras/abstract.tex
\begin{abstract}
Factorised representations for different data models have been intensively studied over the last decades and have underpinned several results in enumerating and counting query results. Important examples include factorised databases, {\DNNF} circuits, Path Multiset Representations, Enumerable Compact Sets, and succinct data representations. On the surface, these representation formats look very different. They all share a circuit-like structure but 
it is unclear how to compare their properties, how algorithms developed for one setting carry over to another, and how to translate succinctness results between them. Furthermore, it is not obvious how to generalise these approaches to other scenarios, where we factorise data using different operations.  

In this work, we present a new unifying algebraic framework, called set-circuits, that allows us to view all previous proposals for factorised representations in database theory through the same lens. We show through several examples that set-circuits generalise many previous approaches and naturally leads us to introduce new variants of factorised representations.
 Thorough set-circuits, we can study these previous representations together,
  while also isolating the important properties which distinguish representation formats. For example, we are able to study 
  the computational complexity of the emptiness, membership, enumeration, and counting problems in a unified way. Although most of these problems are hard in general, we pinpoint concrete examples where they become tractable. For overcoming this hardness barrier, we take inspiration from \emph{knowledge compilation} and leverage several classes of Boolean circuits like decomposability, determinism, and weak-decomposability from Boolean circuits to set-circuits. This lets us distinguish general subclasses of set-circuits in which counting and enumeration problems become tractable. Furthermore, we can leverage succinctness results from knowledge compilation and factorised databases to general subclasses of set-circuits, and even generalise these techniques to prove new succinctness results. Together, this provides a unifying perspective on factorised representation in databases and opens several questions for future work. 
\end{abstract}

%% file: sections/intro.tex
Query evaluation is a major problem in data management, where systems must compute and store potentially large sets of outputs. To overcome this crucial problem, over the last decade researchers  have studied the paradigm of \emph{factorised representations} to avoid explicitly computing the query answers, namely, to represent them in a succinct data structure, which can then be used to enumerate, count or sample the query results. Numerous variants of this approach have been proposed in the literature, such as factorised databases~\cite{DBLP:conf/icdt/OlteanuZ12}, {\DNNF} circuits~\cite{DBLP:journals/jair/DarwicheM02}, Path Multiset Representations~\cite{MartensNPRVV23}, Enumerable Compact Sets~\cite{DBLP:journals/tods/MunozR24}, or succinct data representations~\cite{DBLP:conf/icdt/KimelfeldMN25}, among others. Different approaches are tailored to different output types and applications~\cite{RiverosJV23,BucchiGQRV22,MartensNPRVV23}, making this an important area for data management systems.

On the other hand, it is easy to get overwhelmed by the plethora of data-structures in the literature.
Arguably, it is usually unclear how to compare their properties, how algorithms developed for one setting carry over to another, and how to translate succinctness results between them. Moreover, given a new scenario -- for instance a different data model or compression proposal -- it is difficult to determine how to adapt previous approaches. Thus a more general framework through which to study different factorised representations is desirable.

Recently, Kimelfeld, Martens, and Niewerth~\cite{DBLP:conf/icdt/KimelfeldMN25} proposed understanding factorised representations through the lens of formal language theory. For example, they show that \emph{d-representations}~\cite{DBLP:conf/icdt/OlteanuZ12} in the unnamed perspective (from factorised databases) can be viewed as a type of context-free grammar. This allows them to take a unified perspective on some of the factorised representations proposed in the literature. Moreover, they can then deploy the tools of formal language theory to study these representations. 
While this prior work inspires us, we are motivated by the observation that many factorised representations do not fit into the framework of~\cite{DBLP:conf/icdt/KimelfeldMN25}, like  \emph{d-representations in the named perspective} or {\DNNF} circuits which have been incredibly influential in database theory~\cite{DBLP:journals/sigmod/AmarilliC24}. This is because these representations are unordered and, hence, could be more succinct than context-free grammars, the most succinct representation format investigated in~\cite{DBLP:conf/icdt/KimelfeldMN25}.

In this work, we propose a new unifying algebraic framework, called \emph{set-circuits}, that allows us to view
all previous proposals for factorised representations in database theory through the same lens. Our starting point is not formal language theory, but the observation that different flavours of factorised representations can all be seen as circuits that compute sets. Through set-circuits, we can study these different representations together while also isolating the key properties that distinguish representation formats. 

\paragraph*{Contributions} This paper aims to lay the groundwork for this framework.
After the necessary preliminaries, in Section~\ref{sec:set-circuits} we give numerous examples of settings (old and new) which our approach captures. After this, we want to compare these settings along two axis: algorithmic tractability and succinctness. Broadly speaking, these are the two desirable properties we want for a factorised representation. However, these aspects may be in tension with each other. That is, if we want a more succinct data-structure we may have to accept some loss of algorithmic tractability. We begin the process of studying this framework in the general setting of set-circuits. 

We start this investigation in Section~\ref{sec:problems}, by studying the computational complexity of the emptiness, membership, enumeration, and counting problems in a unified way. Although most of these problems are hard in general, we pinpoint concrete examples where they become tractable. The question then becomes: what additional properties do we need to impose on our set-circuits.

Next, in Section~\ref{sec:classes}, we take inspiration from \emph{knowledge compilation} and generalise several properties of Boolean circuits, like decomposability, determinism, and weak-decomposability, to set-circuits. Given the generality of our setting this is not completely straightforward and casts a different perspective on why these properties yield algorithmic tractability in the Boolean case. Using these generalised properties, we are able to distinguish 
 general subclasses of set-circuits in which counting and enumeration problems become tractable. 
 
Finally, in Section~\ref{sec:separation}, we turn to the succinctness of set-circuits. Here we introduce a principled framework for comparing the succinctness of set-circuits.  We then leverage succinctness results from knowledge compilation and factorised databases to general subclasses of set-circuits. Further, we generalise lower bound techniques based on \emph{communication complexity} from knowledge compilation~\cite{DBLP:conf/ijcai/BovaCMS16} to our setting. 
Due to space limitations many details can be found in the Appendix.

%% file: sections/preliminaries.tex
\paragraph*{Sets, mappings, and relations}
 We use $\{a, b, c\}$ to denote a set and $\bag{a, b, b}$ to denote a bag (i.e., a multiset).
 Given a set $\U$, we write  $\allsets{\U}$ for the \emph{powerset} of $\U$ 
 and by $\allbags{\U}$ the set of all the bags of $\U$.
  For $n \in \bbN$, we write $[n]:= \{1, \dots, n\}$. We use $\Sigma$ to denote a finite alphabet and $\Sigma^*$ to denote the set of all \emph{strings} over $\Sigma$. %
  Given $u, v \in \Sigma^*$, we write $u \cdot v$ for the concatenation of $u$ and $v$.
 
Fix two sets $A$ and $B$. 
A \emph{mapping} $f$ from $A$ to $B$ is a finite partial function $f \colon A \to B$ where $\dom(f) := \{a \in A \mid f(a) \text{ is defined}\}$ is the \emph{domain} of $f$. 
 We write $[a \mapsto b]$ to denote the mapping $f$ with $\dom(f) = \{a\}$ and $f(a) = b$. We write $\cM_{A \to B}$ for the \emph{set of all mappings} from $A$ to~$B$. We say that two mappings $f$ and $g$ are \emph{compatible} iff $f(a) = g(a)$ for every $a \in \dom(f) \cap \dom(g)$. If this is the case, we define the mapping $f \bowtie g \colon \dom(f) \cup \dom(g) \to B$ such that $[f \bowtie g](a) = f(a)$ if $a \in \dom(f)$ and $[f \bowtie g](a) = g(a)$, otherwise.
Note that, if $f$ is not compatible with $g$, then $f \bowtie g$ is not defined. 

In this paper, we will use \emph{relations over named tuples}~\cite{abiteboul1995foundations,ABLMP21}. Let $\bA$ a set of \emph{attributes names}, and $\bD$ a set of values (i.e., a data domain). 
A \emph{tuple} is a mapping $t: \bA \rightarrow \bD$ and a \emph{(named) relation} $R$ is a finite set of tuples with the same attributes, namely, $\dom(t_1) = \dom(t_2)$ for every $t_1, t_2 \in R$.

\paragraph*{Semigroups and semigroupoids}
A \emph{semigroup} is a pair $(\Omega, \circ)$ where $\Omega$ is a set (\emph{the domain}) and $\circ \colon \Omega \times \Omega \rightarrow \Omega$ is an associative binary operation. A \emph{semigroupoid} $(\Omega, \circ)$ generalises semigroups by allowing the binary operation to be partial. Formally, $(\Omega, \circ)$ is a set $\Omega$ along with an  associate partial binary operation~$\circ$, i.e., for all $a, b, c \in \Omega$, we have that $(a \circ b) \circ c$ is defined iff  $a \circ (b \circ c)$ is defined, and in the case where both are defined $(a \circ b) \circ c = a \circ (b \circ c)$. In particular, a semigroup is a semigroupoid. 
For example, the natural numbers with sum $(\bbN, +)$ %
or the set of strings with concatenation $(\Sigma^*, \cdot)$ are examples of semigroups. Instead, the set of mappings $(\cM_{A\to B}, \bowtie)$ is an example of a semigroupoid that is not a semigroup (see Section~\ref{sec:set-circuits} for more examples).

We say that two semigroupoids $(\Omega_1, \circ_1)$ and $(\Omega_2, \circ_2)$ are \emph{isomorphic} if there is a bijection $\beta \colon \Omega_1 \to \Omega_2$ which respects the semigroupoid operations. To be precise, this means that for all $a, b \in \Omega_1$ we have that $\beta(a \circ_1 b) = \beta(a) \circ_2 \beta(b)$, in particular $\beta(a \circ_1 b)$ is defined iff $\beta(a) \circ_2 \beta(b)$ is defined.

Given a semigroupoid  $(\Omega, \circ)$ and a subset $\Lambda \subseteq \Omega$, the set generated by $\Lambda$ is the smallest set $\gen{\Lambda}$ containing $\Lambda$ closed under $\circ$, namely, $\Lambda \subseteq \gen{\Lambda}$ and $x \circ y \in \gen{\Lambda}$ whenever $x, y \in \gen{\Lambda}$ and $x \circ y$ is defined.
Note that $(\gen{\Lambda}, \circ)$ is also a semigroupoid. We call $\gen{\Lambda}$ \emph{the sub-semigroupoid of $(\Omega, \circ)$ generated by $\Lambda$}. If $\gen{\Lambda} = \Omega$ we say that $\Lambda$ \emph{generates~$\Omega$}. We say that a set $\Lambda \subseteq \Omega$ is \emph{irreducible} iff for every $x \in \Lambda$, $x \not \in \gen{\Lambda \setminus \{x\}}$. If $\Lambda$ generates $\Omega$ and is irreducible we call it an \emph{irreducible generating~set}.

\paragraph*{Boolean Circuits and Knowledge Compilation}
A key motivation for us is to generalise notions from \emph{knowledge compilation}. This is a research strand within artificial intelligence which studies sub-classes of Boolean circuits. The aim is to find properties which can be imposed on such circuits to add algorithmic tractability while remaining as succinct as possible \cite{DBLP:journals/jair/DarwicheM02}. 

Formally, a Boolean circuit in \emph{negation normal form} ({\NNF}) is a vertex-labelled directed acyclic graph with a unique sink such that every internal node has fan-in two and is labelled with either  $\wedge$ or $\vee$ and whose sources are each labelled by a variable $x$ or a negated variable $\neg x$.
For a {\NNF}-circuit $C$, we write $\var(C)$ for the set of variables occurring at the input gates of~$C$, and $S(C)$ for the set of satisfying assignments of $C$ (i.e., mappings in $\cM_{ \var(C) \to \{0,1\}}$). For $g$ a gate of $C$ we write $C_g$ for the subcircuit of $C$ rooted at $g$. For notational convenience we always assume an order on the children of every fan-in-two gate $g$ and write $g_{\ell}$ for the first child and $g_r$ for the second child. 

We now define some classes of circuits studied in knowledge compilation. Let $C$ be an {\NNF} circuit and $g$ be a $\wedge$-gate in $C$. Then $g$ is \emph{decomposable} if $\var(C_{g_{\ell}}) \cap \var(C_{g_r}) = \emptyset$. We say that $C$ is \emph{decomposable} if every $\wedge$-gate in $C$ is decomposable and call $C$ a {\DNNF}. 
Let $g$ be a $\vee$-node. %
Then $g$ is \emph{deterministic} if $S(C_{\ell}) \cap S(C_r) = \emptyset$. We say that $C$ is \emph{deterministic} if every $\vee$-gate in $C$ is deterministic. We call a deterministic {\DNNF}  a {\dDNNF}. Similarly, we say that $g$ is \emph{smooth} if $\var{(C_{\ell})} = \var{(C_r)}$ and a circuit $C$ is \emph{smooth} if every $\vee$-gate in $C$ is smooth. Finally, $C$ is \emph{weakly~decomposable} %
if, for every $\wedge$-gate $g$ and $x \in \var(C_{g_{\ell}}) \cap \var(C_{g_r})$, $x$ only occurs positively or~negatively in $C_g$.

%% file: sections/set-circuits.tex
In this section, we introduce \emph{set-circuits}\footnote{The name ``set-circuit'' has been used in the literature before to denote a circuit for representing sets, like in database theory~\cite{AmarilliBMN19} or theoretical computer science~\cite{wegener1985complexity}. We borrow the same name from the literature because our definition naturally generalises these approaches toward the same goal: representing sets.}, a formalism to define sets succinctly based on an algebraic operation (i.e., a semigroupoid). We start by giving the main definition followed by several examples. 

Let $(\Omega, \circ)$ be a semigroupoid. We define a \emph{set-circuit over $(\Omega, \circ)$} to be a vertex-labelled directed acyclic graph with a unique sink such that every internal node has fan-in two and is labelled by either $\circ$ or $\cup$, and
every leaf is labelled by some $a \in \Omega$.
We write $\chi(g)$ for the label of a node $g$. We call a node $g$ of a set-circuit a $\chi(g)$-gate if $\chi(g) \in \{\cup, \circ\}$ and an input gate otherwise. Further, we assume that the children of each internal node are ordered and denote the first child of $g$ by $g_{\ell}$ and the second child by $g_r$ (note that we may have $g_{\ell} = g_r$). 
We call every pair $(g_\ell, g)$ or $(g_r,g)$ an \emph{edge} or a \emph{wire} of $C$.
When the semigroupoid $(\Omega, \circ)$ %
is clear from the context, we drop the reference to it. 

We now define the semantics of a set-circuit $C$
 over $(\Omega, \circ)$. 
Towards this, for a gate $g$ of $C$ we set
\[
S(g) \ := \ 
\begin{cases}
 \ \{\chi(g)\} & \textit{if $g$ is an input gate} \\
		\ S(g_{\ell}) \cup S(g_{r}) & \textit{if $\chi(g) = \cup$} \\
		\ \{a \circ b \, \mid \, a \in S(g_{\ell}), \, b \in S(g_r), \textrm{ and } a \circ b \textrm{ is defined}\} & \textit{if $\chi(g) = \circ$.}
\end{cases} 
\] 
We then set $S(C)$ to be equal to $S(s)$ where $s$ is the sink of $C$. We say that $C$ \emph{computes} or \emph{represents}~$S(C)$. For convenience, we say that the empty circuit represents the empty set. Then set-circuits with inputs $\Omega$ are \emph{complete}, i.e. they can represent any finite subset of~$\Omega$.  Similarly, if $\Lambda$ generates $\Omega$, then set-circuits with inputs $\Lambda$ are complete. 
We define the size of $C$ to be the number of gates in $C$ and denote this by $|C|$. Note that by our fan-in two assumption the number of edges in $C$ is at most twice the number of gates. We write $C_g$ for the subcircuit of $C$ with output gate $g$. Finally, we write $I(C)$ for the set of labels of input gates of $C$ and for a gate $g \in C$ we write $I(g):= I(C_g)$.

Let $C$ be a set-circuit over $(\Omega, \circ)$ with inputs $\Lambda \subseteq \Omega$. Note that if $\Lambda$ is not a generating set for $\Omega$, then we can instead consider $C$ as a circuit over $(\langle \Lambda \rangle, \circ)$. Moreover, if $\Lambda$ is not irreducible then there is some $a \in \Lambda$ such that $a \in \langle \Lambda \setminus \{a\} \rangle$. It follows that we can transform $C$ into a set-circuit with inputs $\Lambda \setminus \{a\}$ by replacing all the inputs $a$ with a set-circuit with inputs $\Lambda \setminus \{a\}$ outputting~$\{a\}$. Based on these considerations it is sometimes natural to have $\Lambda$ be a irreducible generating set~for~$\Omega$.

Set-circuits allows us to capture a diverse range of scenarios in database theory and beyond. 

\begin{example}[Set of Strings]\label{ex:grammars}
	Let $\Sigma$ be a finite alphabet and $(\Sigma^*, \cdot)$ be the semigroup of strings over $\Sigma$ under concatenation. Then a set-circuit over $(\Sigma^*, \cdot)$ represents sets of strings over the alphabet $\Sigma$. One can notice that set-circuits are equivalent to context-free grammars~\cite{DBLP:books/daglib/0016921} for finite languages over $\Sigma$, namely, for every grammar one can construct a circuit of linear size and~vice-versa. 
	
	If we consider $\Sigma$ to be an infinite alphabet, then the set-circuit over $(\Sigma^*, \cdot)$ represents sets of sequences over the alphabet $\Sigma$, and one can see that several factorised representations proposed in the database literature like Enumerable Compact Sets (ECS)~\cite{DBLP:journals/tods/MunozR24}, Path Multiset Representations (PMR)~\cite{MartensNPRVV23}, or succinct data representations~\cite{DBLP:conf/icdt/KimelfeldMN25} are a special case of set-circuits.
\end{example}

\begin{example}[Set of natural numbers]\label{ex:integers}
	Let $(\N, \cdot)$ be the set of natural numbers with multiplication. Then a set-circuit over $(\N, \cdot)$ represents sets of integers. An interesting case is if we restrict the inputs to be prime numbers; this means our circuit $C$ must construct each integer via its prime factorisation. 
	Similarly, one can consider set-circuits over $(\N, +)$%
	; observe 
	that $(\N, +)$ is isomorphic to $(\Sigma^*, \cdot)$ when $|\Sigma| = 1$, although the binary representation %
	in $\bbN$ is exponentially more succinct.
\end{example}

\begin{example}[Multiplicative semigroupoid of \(\bbZ_{n}\)]\label{ex:integers-semigroupoid}
	For $n > 1$, let $\bbZ_n = \{0, \ldots, n-1\}$. Consider the semigroupoid $(\bbZ_n \setminus \{0\}, *)$ such that $k * \ell := (k \cdot \ell) \!\!\mod{n}$ if $(k \cdot \ell) \!\!\mod{n} \neq 0$ and undefined otherwise. Notice that if $n$ is prime, then $(\bbZ_n \setminus \{0\}, *)$ is a semigroup (indeed, it is a group). Otherwise, if $n$ is not a prime, then $(\bbZ_n \setminus \{0\}, *)$ is a semigroupoid but not a semigroup. Then, set-circuits over $(\bbZ_n \setminus \{0\}, *)$ represents subsets in $\bbZ_n \setminus \{0\}$ via multiplication. 
\end{example}

\begin{example}[Factorised DB]\label{ex:factorized-db}	
	Fix sets $A$ and $B$ and consider the semigroupoid of mappings $(\cM_{A \rightarrow B}, \bowtie)$. Then set-circuits over $(\cM_{A \rightarrow B}, \bowtie)$ can represent sets of mappings from $A$ to $B$. 
	
	Recall that %
	$\bA$ is a set of attributes names, and $\bD$ is a set of values (see Section~\ref{sec:preliminaries}). 
	Then we can use set-circuits over $(\cM_{\bA \rightarrow \bD}, \bowtie)$ to represent named relations.
	Indeed, every \emph{d-representation} is a set-circuit over $(\cM_{\bA \rightarrow \bD}, \bowtie)$. 
	Conversely, if a set-circuit $C$ over {$(\cM_{\bA \rightarrow \bD}, \bowtie~)$} such that $\dom(t) = \dom(t')$ for every $t,t' \in S(C)$ and such that the children of every $\bowtie$-gates have disjoint set of attributes (i.e., for every $\bowtie$-gate $g$ of $C$, $\dom(t) \cap \dom(t') = \emptyset$ for every $t \in S(g_\ell)$ and $t' \in S(g_r)$), then $C$ is a d-representation.
	One can easily see that set-circuits are more general than $d$-representations~\cite{DBLP:conf/icdt/OlteanuZ12}.
	Indeed, one can even represent the set of solutions of \emph{non-recursive datalog programs} with circuits over $(\cM_{\bA \rightarrow \bD}, \bowtie)$ of linear size with respect to the database input.
	These d-representations are a representation format emerging from factorised databases~\cite{DBLP:conf/icdt/OlteanuZ12} (also known as $\{\cup, \times\}$-circuits) 
	and they have played an increasingly prominent role within database theory in recent years (see~\cite{DBLP:journals/sigmod/AmarilliC24}).

\end{example}

\begin{example}[Boolean $\NNF$ circuits]\label{ex:circuits}
	Let $X$ be a set of variables. If we consider the special case where $A = X$ and $B = \{0,1\}$, then we can use set-circuits over the semigroupoid of mappings $(\cM_{X \rightarrow \{0,1\}}, \bowtie)$ for representing sets of Boolean assignments.  
	This example is specially useful to represent set of valuations of smooth $\NNF$ circuits. 
	Specifically, for every smooth $\NNF$ circuit $\phi$, we can directly construct a set-circuit $C_{\phi}$ over $(\cM_{X \rightarrow \{0,1\}}, \bowtie)$ that represents the sets of \emph{valuations} that satisfy $\phi$: each input gate $x$ or $\neg x$ is converted into gates $[x \mapsto 1]$ and $[x \mapsto 0]$, respectively. Further, each $\vee$- or $\wedge$-gate is converted into a $\cup$- and $\bowtie$-gate in the set-circuit, respectively. 
	
	Notice that if $\phi$ circuit is not smooth, we can still define  a set-circuit $C_{\phi}$ of valuations that satisfy the circuit; however, each valuations is not necessarily uniquely represented. 
	 For instance, if $\phi$ is $x \vee y$, we construct the set-circuit $C_{\phi} := [x \mapsto 1] \cup [y \mapsto 1]$ which has two outputs, but the formula has three satisfying assignments.
	It is known that every {\NNF} circuit can be made smooth with at most a quadratic blow up \cite{DBLP:journals/jair/DarwicheM02, DBLP:conf/nips/ShihBBA19}. 
\end{example}

\begin{example}[Sets of sets]\label{ex:sets}
	Fix a set $\mathcal{U}$ (the universe). Let $(\allsets{\mathcal{U}}, \Cup)$ be the semigroup where $\Cup$ denotes the union of sets, i.e. $A \Cup B := \{c \, \mid \, c\in A \vee c\in B\}$ for $A, B \in \allsets{\mathcal{U}}$. Then a set-circuit over $(\allsets{\mathcal{U}}, \Cup)$  represents sets of subsets of $\mathcal{U}$. Note in this case we need to ensure we use two different symbols to differentiate the `internal' union (i.e., $\Cup$) from the `external' one (i.e., $\cup$).
	
	As an application, consider the computation of \emph{independent sets} in a tree. Let $T$ be a rooted tree with vertex set $V$ and let $I(T)$ denote the set of independent sets of $T$. Then by a simple dynamic programming algorithm we can construct a set-circuit $C$ over $(\allsets{V}, \Cup)$  representing $I(T)$ in time $O(V)$. 
	In detail, for each vertex $v \in V$ we create two gates 
	$g_0(v)$ and $g_1(v)$ representing the set of independent sets 
	in the subtree rooted at $v$ excluding/including $v$, 
	respectively. If $v$ is a leaf $g_0(v)$ is an input node 
	labelled with $\emptyset$ and $g_1(v)$ is a $\cup$-gate with two children each of which are input gates labelled with 
	$\emptyset$ and $\{v\}$ respectively. 
	If $v$ is an internal 
	node with children $c_1, \dots, c_{\ell}$ then the circuit 
	rooted at $g_1(v)$ is $\Cup_{i \in [\ell]}
	g_0(c_i) \Cup \{v\}$, since if $v$ is in an independent set none 
	of the children of $v$ can be in the independent set. Similarly, the subcircuit rooted at $g_0(v)$ is $\Cup_{i \in [\ell]} (g_0(c_i) \cup g_1(c_i))$.
	
	Note that set-circuits over $(\allsets{\mathcal{U}}, \Cup)$ are a special case of set-circuits over mappings. Indeed if $A = \mathcal{U}$ and  $B$ is a singleton (i.e., $|B| = 1$), then $(\allsets{\mathcal{U}}, \Cup)$ is isomorphic to $(\cM_{A \to B}, \bowtie)$.
\end{example}

\begin{example}[Sets of Bags] \label{ex:bags}
	This is similar to the previous example except that we now work with bags. Formally, fix a set $\setU$ and consider the set $\allbags{\setU}$ of all bags containing elements from $\setU$. We then define $\cupbag$ to denote the union of bags, i.e. $\bag{a_1, \dots, a_k} \cupbag \bag{b_1, \dots, b_\ell} = \bag{a_1, \dots, a_k, b_1, \dots, b_\ell}$. Then clearly $(\allbags{\setU}, \cupbag)$ is a semigroup. Note that one key difference compared to Example~\ref{ex:sets} is that even if $\setU$ is finite $\allbags{\setU}$ may be infinite. Similar to the previous example, one can use set-circuits over $(\allbags{\setU}, \cupbag)$ to represent bags of solutions to a computational problem.
\end{example}

\begin{example}[Sets of vectors] \label{ex:vectors}
	Let $(\Omega, \circ)$ be a semigroupoid and let $k \in \N$. We define $(\Omega^k, \circ^k)$ to be the semigroupoid whose elements are tuples of elements of $\Omega$ of length $k$ and where $\circ^k$ is just $\circ$ applied coordinate-wise, i.e.,
	$(a_1, \dots, a_k) \circ^k (b_1, \dots, b_k) = (a_1 \circ b_1, \dots, a_k \circ b_k)$.
	We stipulate that this product is undefined if $a_i \circ b_i$ is undefined for some~$i \in [k]$. Then a set-circuit over $(\Omega^k, \circ^k)$ represents sets of $k$-dimensional vectors. Notice that, if $(\Omega, \circ)$ is contained in a finite field, then a set-circuit $(\Omega^k, \circ^k)$ can define linear combinations of subspaces in the vector space $\Omega^k$. 
	
	Set-circuits over $(\Omega^k, \circ^k)$ are also useful to represent other semigroups through isomorphism. For example, consider the semigroup $(\N, +)$. Then, it is easy to see that the semigroup of bags $(\allbags{\setU}, \cupbag)$ where $\setU$ is finite and $|\setU| = k$ (Example~\ref{ex:bags}) is isomorphic to $(\bbN^k, +^k)$. Indeed, if $\setU = \{a_1, \ldots, a_k\}$, we can show an isomorphism by mapping every bag $B \in \allbags{\setU}$ to the vector $(m_1, \ldots, m_k) \in \N^k$ where $m_i$ is the multiplicity of $a_i$ in $B$.
	
	We may also wish to define special semigroupoids to decompose larger semigroupoids. For example, for a set $B$ consider the following abstract semigroupoid $(B \cup \set{e}, \eqcirc)$ where $e \not \in B$ and $\eqcirc$ is a partial binary operation such that for $a, b \in B \cup \set{e}$ we have
	\begin{align*}
		a \eqcirc b = \begin{cases}
			a & (a = b) \vee (a = e) \vee (b = e) \\
			\text{undefined} & \text{otherwise}.
		\end{cases}
	\end{align*}
	So $(B \cup \set{e}, \eqcirc)$ is the idempotent semigroupoid with an \emph{identity element $e$} (i.e., $e \circ b = b \circ e = b$ for every $b \in B \cup \set{e}$) such that $\eqcirc$ is undefined whenever possible. Then, for two sets $A$ and $B$ with $k:= |A|$ we have that $\Mp{A}{B}$ is isomorphic to $((B \cup \set{e})^k, \eqcirc^k)$. In detail, fix an enumeration $A = \set{a_1, a_2, \dots, a_k}$ of $A$. Then for $f \in \cM_{A \rightarrow B}$ define $\beta(f) \in (B \cup \set{e})^k$ to be the vector whose $i$-th entry is $f(a_i)$ if $a_i \in \dom(f)$ and $e$ otherwise. Then it is easy to verify that $\beta$ is an isomorphism.
	
	Finally, if $(\Omega, \circ)$ contains an identity element $e$ we define the set of \emph{infinite vectors} $(\Omega^{\infty}, \circ^{\infty})$ where $\Omega^{\infty}$ is defined to be the set of vectors of countable length and finite support. This means that each $(a_1, a_2, \dots ) \in \Omega^{\infty}$ is such that $a_i = e$ for all but a finite number of $i \in \N$. The operation $\circ^{\infty}$ is again just $\circ$ applied coordinate-wise. The idea of restricting to vectors with finite support is that this means each of them has a finite encoding. 
	
	For example, consider the semigroups $(\N, +)$ and $(\mathbb{N} \setminus \{0\},\cdot)$. Then one can easily check that $(\mathbb{N} \setminus \{0\},\cdot)$ is isomorphic to $(\N^{\infty}, +^{\infty})$. Towards this, let $p_i$ denote the $i$-th prime and let $a \in \mathbb{N} \setminus \{0\}$. Then by the fundamental theorem of arithmetic $a$ has a unique prime factorisation. Now let $\beta(a) \in \N^{\infty}$ be such that the $i$-th entry is $m_i$ if the prime $p_i$ occurs in the prime factorisation of $a$ with multiplicity $m_i$. Then it is easy to verify that $\beta$ is an isomorphism.
\end{example}

\begin{remark}
	One might wonder if we really need to work with semigroupoids or if we could make do with just semigroups. One reason for using semigroupoids is that it makes our setting more general. In particular, we can capture the important settings of factorised databases and Boolean {\NNF} circuits. In Appendix~\ref{ap:semigroupoid-to-semigroup}, we consider a natural proposal for how we could always work with semigroups and highlight its limitations.
\end{remark}

\begin{remark}
	Note that if $(\Omega, \circ)$ is a monoid, then we may view our circuits as being over a semiring. Circuits over semirings have been studied before within database theory, in particular for studying \emph{query provenance} in the framework of Green, Karvounarakis and Tannen~\cite{DBLP:conf/pods/GreenKT07}, see for example~\cite{fan2024tight,DBLP:conf/icdt/DeutchMRT14}, as well as elsewhere within theoretical computer science, for example \cite{jerrum1982some,DBLP:journals/mst/Jukna15,DBLP:conf/icml/FriesenD16}. 

	However, there are several differences to our approach. Firstly, we do not require that $(\Omega, \circ)$ is a monoid. Secondly, and perhaps more importantly, our perspective is very different from this work since we are focussed on representing a set rather than a function. As such the inputs to our circuits are elements, whereas normally in a semiring circuit the input is a variable which is then assigned an element in the semiring. Moreover, we are motivated by the algorithmic questions introduced in the next sections. But these tasks, e.g. counting and enumeration, are fundamentally about sets. So our investigations in later sections are orthogonal to previous work on semiring circuits.
\end{remark}

%% file: sections/problems.tex
In the previous section, we saw that set-circuits can naturally represent sets in a wide range of scenarios.  Often, the set is an answer to a computational problem. For example, the set of all answers to a database query (Example~\ref{ex:factorized-db}), or the set of all satisfying assignments of a Boolean circuit (Example~\ref{ex:circuits}), or the set of all independent sets in a graph (Example~\ref{ex:sets}). These sets may be very large, for instance if our set is the result of a join query. Therefore, it is natural to represent these sets with set-circuits, which in many cases are more compact. However, since the object of interest is the represented set rather than the representation itself, we want to extract information about the set from its representation efficiently (i.e., in polynomial time in the size of the set-circuit).

We formalise this research question by considering algorithmic problems whose input is a set-circuit. Specifically, we consider four main problems for set-circuits over a fixed semigroupoid~$(\Omega, \circ)$.
	\begin{center}
	\begin{tabular}{ll}
		\problemx{NonEmptyness($\Omega, \circ$)}
		{A set-circuit $C$ over $(\Omega, \circ)$.}
		{Is $S(C) \neq \emptyset$?} \!\!\!\!\! & 
		\problemx{Counting($\Omega, \circ$)}
		{A set-circuit $C$ over $(\Omega, \circ)$.}
		{Compute $|S(C)|$.}  \\
		\problemx{Membership($\Omega, \circ$)}
		{A set-circuit $C$ over $(\Omega, \circ)$ \\ & and  $a \in \Omega$.} 
		{Is $a \in S(C)$?}\!\!\!\! & 
		\problemx{Enumeration($\Omega, \circ$)}
		{A set-circuit $C$ over $(\Omega, \circ)$.}
		{Enumerate the elements of $S(C)$ without repetition.} 
	\end{tabular}
	\end{center}

All these problems are motivated by our database perspective: given the set of answers to a query evaluation problem, we want to check whether this set is non-empty, check whether a specific solution is in it, or count or enumerate all solutions.
In particular, the decision problems \problemname{NonEmptyness} and \problemname{Membership} provide useful lower bounds for the computational problems \problemname{Counting} and \problemname{Enumeration}.
Further, all of them, except \problemname{Membership}, are generalisations of problems considered in knowledge compilation~\cite{DBLP:journals/jair/DarwicheM02}. 

Since we are now working with different semigroupoids, we measure the complexity of algorithms with respect to the size of a reasonable encoding of $C$. 
Formally, given a semigroupoid $(\Omega, \circ)$, we assume the existence of a \emph{size} function $|\cdot|$ such that $|a|$ represents the number of bits needed to encode $a \in \Omega$ in a reasonable computational model (e.g., in the RAM model). 
For instance, if the semigroupoid is $(\bbN, \cdot)$ (Example~\ref{ex:integers}), then $|n|$ is the binary encoding of $n$, that is $|n| =  \Theta(\log(n))$.
Then the size of a set-circuit $C$ is defined to be 
$
||C|| := |C| + \sum_{g \text{ is an input to } C} |\chi(g)|.
$

We say that one of the above problem is \emph{efficiently solvable} if it can be solved in polynomial time in the circuit representation $||C||$. 
To simplify the complexity analysis, we assume that $\circ$ is polynomial time computable, i.e., given $a, b \in \Omega$, we can compute $a \circ b$ in time polynomial in $|a| + |b|$. Note this holds for all examples considered in this paper.

Observe, that if $(\Omega, \circ)$ is a finite semigroupoid, then all problems above are in polynomial time over $||C||$ since the set $S(C)$ is of constant size with respect to $||C||$ (as $\Omega$ is fixed). For this reason, in some cases 
 we generalise the above problems over 
classes of enumerable semigroupoids $\{(\Omega_k, \circ_k)\}_{k \in \bbN}$ where the input set-circuit $C$ is over $(\Omega_k, \circ_k)$ for some $k \in \bbN$. For example, we have the problem $\problemname{NonEmptyness}(\{\bbZ_n \setminus \{0\}, *\}_{n\in \bbN})$ where each set-circuit is over some multiplicative semigroupoids (Example~\ref{ex:integers-semigroupoid}). Note that, in this scenario, the semigroupoid is not fixed; rather, it is parameterised by $k$, so the input circuit $C$ is over $(\Omega_k, \circ_k)$. In this case, we assume that the size of $k$ (in binary) is less than $||C||$, so polynomial time in $||C||$ means polynomial in $||C||$ and $k$. 

\paragraph{The complexity of \problemname{NonEmptyness} and \problemname{Membership}} 
We now study the computational complexity of $\NonEmptyness$ and $\Membership$ for the semigroupoids and semigroups considered in Section~\ref{sec:set-circuits}.

For \NonEmptyness, the complexity differ for different semigroupoids. In particular, for semigroups like $(\bbN, \cdot)$ or $(\allsets{\mathcal{U}}, \Cup)$ the $\NonEmptyness$ problem is trivially in polynomial time (i.e., every set-circuit is non-empty). The interesting case is when $(\Omega, \circ)$ is not a semigroup.

\begin{restatable}{theorem}{theoEmptyness}
	\label{theo:emptyness}
	$\NonEmptyness(\{(\bbZ_n \setminus \{0\}, *)\}_{n \in \bbN})$ is in polynomial time (Example~\ref{ex:integers-semigroupoid}).
	On the other hand,	
	$\NonEmptyness(\cM_{A \rightarrow B}, \bowtie)$ is $\NP$-hard for $|A| = \infty$ and $|B| \geq 2$ (Example~\ref{ex:factorized-db}). 
\end{restatable}
All other examples in Section~\ref{sec:set-circuits} form semigroups and are trivially in polynomial time. In particular, $\NonEmptyness(\cM_{A \rightarrow B}, \bowtie)$ is in polynomial time when $|B| = 1$ since it forms a semigroup. 
Unfortunately, $\Membership$ is $\NP$-hard for most of the semigroupoids in Section~\ref{sec:set-circuits}.

\begin{restatable}{theorem}{theoMembership}\label{theo:membership}
	$\Membership$ is $\NP$-hard for the following semigroupoids:
	\begin{enumerate}
		\item Set of natural numbers (Example~\ref{ex:integers}): $(\bbN, \cdot)$ and $(\bbN, +)$.
		\item The class of multiplicative semigroupoids of $\bbZ_n$ (Example~\ref{ex:integers-semigroupoid}): $(\bbZ_n \setminus \{0\}, *)_{n \in \N}$.
		\item Semigroupoid of mappings (Example~\ref{ex:factorized-db}): $(\cM_{A \rightarrow B}, \bowtie)$ for $|A| = \infty$ and $|B| \geq 1$.
		\item Sets of sets where $\U$ is infinite (Example~\ref{ex:sets}): $(\allsets{\mathcal{U}}, \Cup)$.
		\item Sets of bags where $\U$ is infinite (Example~\ref{ex:bags}): $(\allbags{\setU}, \cupbag)$.
	\end{enumerate}
\end{restatable}

Note that the problems above are not necessarily in \NP. The reason is that a certificate witnessing that $a \in S(C)$ is not necessarily of polynomial size in $||C||$ and $|a|$ (see Section~\ref{sec:classes}). In this work, we aim to separate tractable from intractable cases; for this reason, we leave the problem of determining an upper bound for membership to future work. 

Checking that a satisfying assignment satisfies an {\NNF} circuit $C$ can be solved in time $O(|C|)$ using a simple bottom-up algorithm. In particular, this algorithm applies to \emph{smooth} NNF circuits. However, as explained in Example~\ref{ex:circuits}, our reduction from Boolean {\NNF} circuits to sets circuits over $(\cM_{X \rightarrow \{0,1\}}, \bowtie)$ does not apply to non-smooth circuits. This explains why we have that $\Membership(\cM_{X \rightarrow \{0,1\}}, \bowtie)$ is $\NP$-hard, but membership of Boolean {\NNF} circuit is not. In contrast, $\Membership$ of compact representations of sets of tuples using set-circuits over $(\cM_{\bA \rightarrow \bD}, \bowtie)$ is always $\NP$-hard. This highlights a difference between compact representations in Boolean NNF circuits and factorised representations of relational databases.

It is interesting to identify semigroupoids $(\Omega, \circ)$ where both problems, $\NonEmptyness(\Omega, \circ)$ and $\Membership(\Omega, \circ)$ are tractable. We can show this for the following examples.

\begin{restatable}{proposition}{propTractable}\label{prop:tractable}
	$\NonEmptyness$ and $\Membership$ are both in polynomial time for:
	\begin{enumerate}
		\item Set of strings (Example~\ref{ex:grammars}): $(\Sigma^*, \cdot)$.
		\item Set of natural numbers in unary (Example~\ref{ex:integers}): $(\bbN, +)$.
		\item Semigroupoid of mappings (Example~\ref{ex:factorized-db}): $(\cM_{A \rightarrow B}, \bowtie)$ for $|A| < \infty$. 
	\end{enumerate}
\end{restatable}

The three cases are direct: the first two use standard results from context-free grammars~\cite{DBLP:books/daglib/0016921}, and the last exploits the size of the represented set of $(\cM_{A \rightarrow B}, \bowtie)$ when $|A| < \infty$. Nevertheless, Proposition~\ref{prop:tractable}(1) is interesting since it shows that $(\Sigma^*, \cdot)$ and $(\cM_{A \rightarrow B}, \bowtie)$ (when $|A| = \infty$) radically differ in terms of complexity of $\NonEmptyness$ and $\Membership$. Contrary to the formal language perspective of factorised representations~\cite{DBLP:conf/icdt/KimelfeldMN25}, the settings $(\Sigma^*, \cdot)$ and $(\cM_{A \rightarrow B}, \bowtie)$ do differ for named relations, at least in terms of complexity. This result provides evidence that they are not necessarily equivalent, or at least they should not necessarily be compared under the same lens. 

For sets of vectors $(\Omega^k, \circ^k)$ (Example~\ref{ex:vectors}), one may ask how the complexity of these problems relates to that of the base semigroupoid $(\Omega, \circ)$. The following lemma relates them in one direction.

\begin{restatable}{lemma}{lemmaVectors}\label{lemma:vectors}
	Let $(\Omega, \circ)$ be a semigroupoid and let $k \in \N \cup \{\infty\}$. Then if $\NonEmptyness(\Omega^k, \circ^k)$ is in polynomial time, then so is $\NonEmptyness(\Omega, \circ)$. The same holds for $\Membership(\Omega^k, \circ^k)$.
\end{restatable}

In particular, if $\NonEmptyness(\Omega, \circ)$ is hard, so is  $\NonEmptyness(\Omega^k, \circ^k)$. This extends all the hardness results from Theorem~\ref{theo:emptyness} and~\ref{theo:membership} to their vector extensions. Notice that the reverse direction does not hold. To see this note that by Example~\ref{ex:vectors} that $\Mp{A}{B} \cong ((B \cup \set{e})^k, \eqcirc^k)$ where $A = \{a_1, \ldots, a_k\}$. We saw above that \problemname{NonEmptyness} and \problemname{Membership} are hard for $\Mp{A}{B}$ for $|A| = \infty$ and $|B| < \infty$. However, it is easy to see that they are in quadratic time for $((B \cup \set{e}), \eqcirc)$.

\paragraph{The complexity of \problemname{Counting} and \problemname{Enumeration}} 

The results of the previous section allow us to show that \problemname{Counting} is hard for almost all semigroupoids considered in Section~\ref{sec:problems}, and that \problemname{Enumeration} is hard for some of them. 
Indeed, hardness for \problemname{Counting} (i.e., $\#\textsc{P}$-hard) follows immediately for all those semigroupoids where it is already hard to check \problemname{NonEmptyness}. In fact by a simple trick we can see that hardness of \Membership also implies hardness of \Counting. 

\begin{restatable}{lemma}{lemmaCounting}\label{lemma:counting} \label{lem:reduct-membership-to-counting}
	If $\problemname{Counting}(\Omega, \circ)$ can be solved in polynomial time, then so can $\problemname{Membership}(\Omega, \circ)$.
\end{restatable}

From this it follows that \problemname{Counting} is intractable for all semigroupoids considered above except from the ones in Proposition~\ref{prop:tractable} where \problemname{NonEmptyness} and~\problemname{Membership} are efficiently solvable. However, it is well know that counting the number of words of a given length produced by a context-free grammar is $\#\textsc{P}$-hard. We can extend this to any alphabet.

\begin{restatable}{lemma}{lemmaCountWords}\label{lemma:count-words}
	Let $\Sigma$ be an alphabet with $|\Sigma| \geq 1$. Then  $\problemname{Counting}(\Sigma, \cdot)$ is $\# \textsc{P}$-hard. In particular, $\problemname{Counting}(\bbN, +)$ is $\# \textsc{P}$-hard even when we encode natural numbers in unary. 
\end{restatable}

By Lemmas~\ref{lemma:counting} and~\ref{lemma:count-words}, we obtain that \problemname{Counting} is $\#\textsc{P}$-hard for all semigroupoids considered in this paper, with the exception of $(\cM_{A \rightarrow B}, \bowtie)$ for $|A| < \infty$, where the number of outputs of a circuit over $(\cM_{A \rightarrow B}, \bowtie)$ is at most polynomial in the size of $||C||$.
 
Polynomial time is not a sensible way to measure the complexity of \problemname{Enumeration}~\cite{Segoufin13}. %
A more standard approach in database theory requires a guarantee on the time to produce the first output, which we call the \emph{preprocessing time}, and the time between successive outputs, which we call the \emph{delay}. 
A generous notion allows polynomial preprocessing and polynomial delay. Clearly, if the emptiness problem is not in polynomial time, then this is impossible. However, we do not know of a general way to reduce from the hardness of \Membership~or \Counting~to the hardness of \Enumeration. In general, we lack good lower-bound techniques for enumeration problems; we conjecture that for all infinite semigroupoids we have considered, the enumeration problem is hard.

\paragraph{Restrictions over the semigroupoid} For suitable semigroupoids, all of the aforementioned problems are hard. It is therefore natural to ask under which restrictions we recover tractability. There are two different dimensions along which we can restrict inputs. Firstly, we can restrict the semigroupoids we consider. Secondly, we can require that our set-circuits satisfy certain properties. 

We focus mainly on this second dimension in the next section (Section~\ref{sec:classes}) because,  for many semigroupoid cases, we care about the above problems being hard. However, it would be interesting to know which properties or axioms over the semigroupoid make the above problems~tractable. (e.g., Theorem~\ref{theo:emptyness}). We leave this open question for future work (see also Section~\ref{sec:conclusions}).

%% file: sections/classes_new.tex
We saw in the previous section that basic algorithmic problems are often hard for set-circuits. More precisely, for the vast majority of the natural semigroupoids we considered, either the $\NonEmptyness$ or the $\Membership$ problem is hard, and the $\Counting$ problem is harder than both.
This motivates studying subclasses of set-circuits. That is, we want to impose restrictions on our circuits that increase their algorithmic tractability. There is a natural way to do this: generalise the classes of circuits studied in previous settings, such as knowledge compilation or formal language theory. Here, we focus on the most well-studied ones in the literature, namely \emph{decomposability}, \emph{determinism}, and \emph{unambiguity}, which together imply tractability in their corresponding settings. For set-circuits, this is even more subtle, since we are reasoning for every semigroupoid and, hence, more restrictions may be needed. We continue by defining the properties and using them to obtain tractability for the counting and enumeration problems on set-circuits.

\paragraph{The main classes} In the following, fix $(\Omega, \circ)$ to be a semigroupoid and 
let $C$ be a set-circuit over~$(\Omega, \circ)$. We consider the following two classes of properties over set-circuits.
\begin{enumerate}
	\item \textbf{Unambiguous.} We say that a $\cup$-gate $g$
	is \emph{unambiguous} if $S(g_{\ell}) \cap S(g_r) = \emptyset$. We say that a $\circ$-gate $g$ is \emph{unambiguous} if for every $a_1, a_2 \in S(g_{\ell})$ and $b_1, b_2 \in S(g_{r})$ such that $a_1 \circ b_1 = a_2 \circ b_2$, it holds that $a_1 = a_2$ and $b_1 = b_2$. We say that $C$ is $\cup$-unambiguous if every $\cup$-gate in $C$ is unambiguous, $\circ$-unambiguous if every $\circ$-gate in $C$ is unambiguous, and unambiguous if it is $\circ$- and $\cup$-unambiguous.

	\item \textbf{Safe.} We say that a $\circ$-gate $g$ of $C$ is \emph {safe} if $a \circ b$ is defined for all $a \in S(g_{\ell})$ and $b \in S(g_r)$. $C$~is safe if every $\circ$-gate of $C$ is safe. 
\end{enumerate} 

It is fairly clear that $\cup$-unambiguity corresponds to the property of determinism from knowledge compilation, and that unambiguity corresponds to unambiguous grammars in formal language theory, as proposed in other factorised representations such as Enumerable Compact Sets~\cite{DBLP:journals/tods/MunozR24}.  We show below that $C$ is unambiguous iff every element of $S(C)$ has a unique derivation; hence the name.  
Regarding safeness, this property corresponds to the property of \emph{weak decomposability} of {\NNF} circuits~\cite{DBLP:conf/aaai/IllnerK24}.
Note that if $(\Omega, \circ)$ is a semigroup then every set-circuit over $(\Omega, \circ)$ is safe. 
Moreover, if $C$ is a safe set-circuit, then $S(C) = \emptyset$ iff $C$ is the empty circuit, which implies that \problemname{NonEmptyness} is in constant time for every semigroupoid when we restrict to safe set-circuits. 

Our motivation of such properties is to recover and generalise the good tractability properties of smooth {\dDNNF} circuits and unambiguous context-free grammars. 

\begin{example} \label{ex:circuit_unambiguous}
	If we have a smooth $\NNF$-circuit $\phi$ and apply the relabelling $C_\phi$ from  Example~\ref{ex:circuits}, we obtain a set-circuit $C_\phi$ over $(\Mp{X}{\{0,1\}}, \bowtie)$. One can easily check that $C_{\phi}$ is always $\bowtie$-unambiguous. 
	Moreover, if $\phi$ is deterministic then $C_\phi$ is also $\cup$-unambiguous and so it is simply unambiguous.
	However, $C_\phi$ may not be safe. For example if $\phi = x \wedge \neg x$, then $C = \{x \mapsto 1\} \bowtie \{x \mapsto 0\}$ which is not safe since  $\{x \mapsto 1\} \bowtie \{x \mapsto 0\}$ is undefined. 
	Nevertheless, if we additionally assume that $\phi$ is decomposable, we get that $C_\phi$ is safe.
	Then we see that every smooth {\dDNNF} circuit $\phi$ corresponds to an unambiguous and safe set-circuit $C_\phi$. 
\end{example}

\begin{example} \label{ex:contextfree_unambiguous}
	Consider a set-circuit $C$ over $(\Sigma^*, \cdot)$  which is equivalent to a context free grammar for a finite language. Since $(\Sigma^*, \cdot)$ forms a semigroup, $C$ is always safe. Further, if $C$ is equivalent to an unambiguous context-free grammar, then $C$ is also unambiguous. 
\end{example}

\paragraph{Unique certificates of unambiguous set-circuits} If a set-circuit $C$ is unambiguous then intuitively there is a unique way to derive each element of $S(C)$ in $C$. Moreover, if $C$ is also safe then the reverse implication holds. Indeed, this will allow us to 
 count $|S(C)|$ or enumerate $S(C)$.

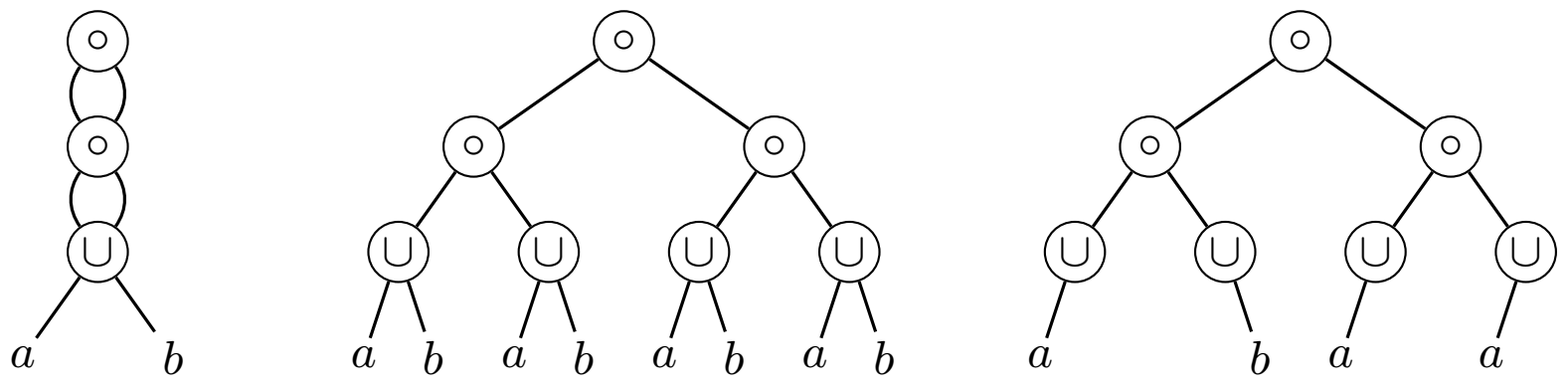
\begin{figure}[t]
	\centering \small
	\begin{tikzpicture}[
		gate/.style={
			circle, draw, minimum size=4mm,
			inner sep=0pt
		},
		inp/.style={inner sep=1.5pt},
		wire/.style={semithick}
		]
		
		\begin{scope}
			\node[inp]  (a)  at (-0.5,0) {$a$};
			\node[inp]  (b)  at ( 0.5,0) {$b$};
			\node[gate] (u)  at (0,0.7) {$\cup$};
			\node[gate] (g)  at (0,1.4) {$\circ$};
			\node[gate] (r)  at (0,2.1) {$\circ$};
			
			\draw[wire] (a) -- (u);
			\draw[wire] (b) -- (u);
			\draw[wire] (u) to[bend left=35] (g);
			\draw[wire] (u) to[bend right=35] (g);
			\draw[wire] (g) to[bend left=35] (r);
			\draw[wire] (g) to[bend right=35] (r);
			
			\node at (0,-0.65) {(a) Circuit $C$};
		\end{scope}
		
		\begin{scope}[xshift=3.5cm]
			\foreach \i/\x in {
				1/-1.5, 2/-0.5, 3/0.5, 4/1.5
			}{
				\node[inp] (a\i) at (\x-0.23,0) {$a$};
				\node[inp] (b\i) at (\x+0.23,0) {$b$};
				\node[gate] (u\i) at (\x,0.7) {$\cup$};
				
				\draw[wire] (a\i) -- (u\i);
				\draw[wire] (b\i) -- (u\i);
			}
			
			\node[gate] (g1) at (-1,1.4) {$\circ$};
			\node[gate] (g2) at ( 1,1.4) {$\circ$};
			\node[gate] (r)  at ( 0,2.1) {$\circ$};
			
			\draw[wire] (u1) -- (g1);
			\draw[wire] (u2) -- (g1);
			\draw[wire] (u3) -- (g2);
			\draw[wire] (u4) -- (g2);
			\draw[wire] (g1) -- (r);
			\draw[wire] (g2) -- (r);
			
			\node at (0,-0.65) {(b) Unfolding $F$};
		\end{scope}
		
		\begin{scope}[xshift=8cm]
			\foreach \i/\x/\val/\dx in {
				1/-1.5/a/-0.23,
				2/-0.5/b/0.23,
				3/0.5/a/-0.23,
				4/1.5/a/-0.23
			}{
				\node[inp] (v\i) at (\x+\dx,0) {$\val$};
				\node[gate] (u\i) at (\x,0.7) {$\cup$};
				
				\draw[wire] (v\i) -- (u\i);
			}
			
			\node[gate] (g1) at (-1,1.4) {$\circ$};
			\node[gate] (g2) at ( 1,1.4) {$\circ$};
			\node[gate] (r)  at ( 0,2.1) {$\circ$};
			
			\draw[wire] (u1) -- (g1);
			\draw[wire] (u2) -- (g1);
			\draw[wire] (u3) -- (g2);
			\draw[wire] (u4) -- (g2);
			\draw[wire] (g1) -- (r);
			\draw[wire] (g2) -- (r);
			
			\node at (0,-0.65) {(c) Certificate $T$};
		\end{scope}
		
	\end{tikzpicture}
	\caption{A set-circuit $C$, its unfolding $F(C)$,
		and one of its certificates $T$. Here we have that $x_T = abaa$. Observe, that 
		different copies of the same $\cup$-gate in $F(C)$
		may have different children in $T$. Moreover, note that no subcircuit of $C$ has output 
		$\{abaa\}$.}
	\label{fig:certificate-traversal}
\end{figure}

To formalise these remarks, we introduce the notion of a \emph{certificate} of $C$, which generalises the notion of a certificate of a {\NNF} circuit, see e.g \cite{DBLP:conf/ijcai/BovaCMS16}. The idea is that a certificate is a derivation in $C$. Formally, we define $F(C)$, the \emph{unfolding of $C$} to be the circuit obtained by unfolding $C$ into a tree. This is a standard circuit construction where we go top-down in the circuit and iteratively replace at each gate $g$ the circuits $C_{g_{\ell}}$ and $C_{g_r}$ with disjoint copies. Then we define a \emph{certificate $T$ of $C$} to be a subcircuit of $F(C)$ with the following properties: (1) the output gate of $F(C)$ is a gate of $T$; (2) if a $\circ$-gate $g$ is a gate of $T$ then both children of $g$ in $F(C)$ are gates of $T$ (i.e., both are connected to $g$); and (3) if a $\cup$-gate $g$ is in $T$ then exactly one child of $g$ in $F(C)$ is also a gate of $T$. See Figure~\ref{fig:certificate-traversal}.%

Since $T$ is a subset of $F$, its underlying graph is a tree. In addition, since every $\cup$-gate in a certificate $T$ has fan-in one, it follows that $|S(T)| \le 1$. Moreover, $|S(T)|=1$ iff $T$ is safe, in which case we write $a_T$ for the unique element of $S(T)$. It is easy to see that $a_T \in S(C)$ and that every $a \in S(C)$ satisfies $a=a_T$ for some certificate $T$. We say that $T$ \emph{is a certificate} for $a_T$. 

\begin{remark}
	In knowledge compilation, certificates are subcircuits of $C$, that is we do not need to consider the unfolding $F$. This works since they always assume decomposability. Since we do not assume this, we need to be more careful in our definition, again see Figure~\ref{fig:certificate-traversal}.
\end{remark}

\begin{restatable}{lemma}{lemmaUniqueCertificates}
	\label{lem:unambiguous_then_unique_certificates}
	If a set-circuit $C$ is unambiguous then every $a \in S(C)$ has a unique certificate. Moreover, if a safe set-circuit $C$ is such that every $a \in S(C)$ has a unique certificate, then $C$ is unambiguous.
\end{restatable}

\paragraph{{\Counting} over safe unambiguous set-circuits}
By Lemma~\ref{lem:unambiguous_then_unique_certificates}, to compute $|S(C)|$ for a safe, unambiguous circuit $C$ it suffices to count the certificates of $C$. This leads to the following.

\begin{restatable}{theorem}{theoCounting}
	\label{theo:safe+unambiguous-then-counting}
	Let $C$ be a safe and unambiguous set-circuit. Then $|S(C)|$ can be computed in time $O(|C| \cdot \log(|S(C)|) \cdot \log(\log(|S(C)|)))$.
\end{restatable}

Note that we need time $\log(|S(C)|)$ just to write down the output.
At this point a subtlety about the complexity of counting arises which we brushed under the carpet in Section~\ref{sec:problems}: namely that $|S(C)|$ could be doubly-exponential in $|C|$. 

\begin{example}
	Let $(\{a,b\}^{\ast},\circ)$ be the semigroupoid of words over $\set{a,b}$. Now consider the sequence $(C_i)_{i \in \N}$  of safe and unambiguous set-circuits over $(\{a,b\}^{\ast},\circ)$ with $C_0:= (a \cup b)$ and $C_{i} := C_{i-1} \circ C_{i-1}$, for $i \ge 1$. We depict $C_2$ in Figure~\ref{fig:certificate-traversal}. Then it is easy to see that $S(C_n)$ consists of all words over $\{a,b\}$ of length $2^n$. Therefore, $|S(C_n)| = 2^{2^n}$ but $|C(n)| = O(n)$. So trivially $\Counting(\{a,b\}^{\ast},\circ)$ cannot be in polynomial, since we may need exponential in $|C|$ just to write down $|S(C)|$. 
\end{example}

The point is that as we have defined \problemname{Counting}, our input is only $C$ and so trivially counting is intractable in such cases. However, this just says our notion of tractability is not reasonable. To formalise a more sensible notion, let $\mathsf{C}$ be a class of set-circuits (e.g., the class of all safe and unambiguous set-circuits over some semigroupoid $(\Omega, \circ)$). Then we define the following problem.

\problem{Counting-Bounded($\mathsf{C}$)}
{A set-circuit $C \in \mathsf{C}$ and an integer $n$ encoded in binary}
{$|S(C)|$ if $|S(C)| \le n$, otherwise $\infty$.}

Clearly, this problem is easier than \problemname{Counting}. The algorithm of Theorem~\ref{theo:safe+unambiguous-then-counting} can easily be adapted to solve
\problemname{Counting-Bounded($\mathsf{C}$)}, where $\mathsf{C}$ is the class of all safe and unambiguous set-circuits over some $(\Omega, \circ)$, in time $O(|C| \cdot \log(n) \cdot \log(\log(n)))$. It simply terminates whenever a number more than $2^n$ is computed for the first time. Moreover, our hardness proofs for counting from Section~\ref{sec:problems} can also be adapted to this modified problem.
We next show that, for the semigroupoid of mappings $(\cM_{A \rightarrow B}, \bowtie)$ (i.e., factorised databases), both safeness and unambiguity are needed for tractable~counting.

\begin{restatable}{proposition}{propNoCounting}\label{prop:not-unambiguous-or-safe-intractable-counting-factorised}
	Let $A$ and $B$ be sets with $|A| = \infty$ and $|B| \geq 2$, $\mathsf{C_{\operatorname{safe}}}$ be the class of all safe set-circuits over $(\cM_{A \rightarrow B}, \bowtie)$ and $\mathsf{C_{\operatorname{unamb}}}$ be the class of all unambiguous set-circuits over $(\cM_{A \rightarrow B}, \bowtie)$.
	Then \problemname{Counting-Bounded($\mathsf{C_{\operatorname{safe}}}$)} and \problemname{Counting-Bounded($\mathsf{C_{\operatorname{unamb}}}$)} are $\#P$-hard.
\end{restatable}

  So safeness and unambiguity are jointly sufficient and individually necessary for efficient counting for the semigroupoid of mappings. An interesting question is whether this also holds for other classes of semigroupoids. We leave this for future work. 

Note that a safe set-circuit represents the emptyset iff it is the empty circuit; so solving \NonEmptyness~is trivial for such circuits. Unfortunately, we do not know how to relate the safe and unambiguous property for solving the {\Membership} problem, and we leave this for future work. In Appendix~\ref{app-sec:enumeration}, we show how to use both properties to solve the \Enumeration~ problem~efficiently. 

\paragraph{On the formalisation of decomposability in set-circuits}

Decomposability is a fundamental property in knowledge compilation for finding circuit classes with good properties: it can be checked in quadratic time in the circuit size, and it implies safeness.
So, it is natural to ask whether one can provide a  generalisation of decomposability to set-circuits over any semigroupoid. We see the following property as the natural generalisation of decomposability, which will be useful in the next sections to prove the separation of circuit classes.

\begin{enumerate}
	\setcounter{enumi}{2}
	\item \textbf{Disjoint.} We say that $g$ a gate of $C$ is \emph{disjoint} if for all $a \in I(g_{\ell})$ and $b \in I(g_{r})$, it holds that $a \neq b$. 
	We say that $C$ is \emph{$\circ$-disjoint} or \emph{$\cup$-disjoint} if every $\circ$-gate or $\cup$-gate in $C$ is disjoint, respectively, and $C$ is \emph{disjoint} if every gate is disjoint.  
\end{enumerate} 

Note that if a set-circuit $C$ is disjoint and every input gate has a distinct label then the underlying graph of $C$ is a tree, namely, $C$ is really a formula rather than a circuit. This property has also been considered in factorised databases via f-representations~\cite{DBLP:conf/icdt/OlteanuZ12}. 

We focus specifically on $\circ$-disjointness, which is inspired by decomposability. However, they are not equivalent for $\NNF$ circuits. 
To be precise, let $\phi$ be a smooth {\NNF}-circuit and $C_{\phi}$ be the relabelling into a set-circuit over $(\cM_{X \rightarrow \{0,1\}}, \bowtie)$ from Example~\ref{ex:circuits}. 
If an $\wedge$-gate $g$ is decomposable in $\phi$, then $g$ is $\circ$-disjoint in $C_{\phi}$. Clearly, the other direction is not true: $[x \mapsto 0] \circ [x \mapsto 1]$ is $\circ$-disjoint, but its translation is not a {\DNNF} circuit. On the other hand, if $g$ is $\circ$-disjoint and safe in $C_{\phi}$, then the $\wedge$-gate $g$ is decomposable in $\phi$. The key insight is that while decomposability is a purely syntactic property, to generalise it to set-circuits we also need a semantic property (safeness). Intuitively, the reason is that while it is easy to syntactically test whether a product is undefined in $(\Mp{A}{B}, \bowtie)$, this is not the case in general for semigroupoids.

One nice property of $\circ$-disjointness is that it ensures that allows us to identify each certificate $T$ of a set-circuit $C$ with a subcircuit of $C$ (see Section~\ref{sec:separation}). In particular, this ensures each certificate has size $O(|C|)$. This, among other things, leads us to conjecture that imposing safety and $\circ$-disjointness on a set-circuit should improve its algorithmic tractability in general. We have not seen this in the simple algorithmic applications considered here, where we only needed safety and unambiguity. However, it is well-known that the safe subclass of {\NNF} circuits (recall these is the weakly decomposable fragment) is less algorithmically powerful than {\DNNF} \cite{DBLP:conf/soda/MeelC26,DBLP:conf/aaai/Illner25}. These results, imply for example, that while approximate counting is in polynomial time for safe and $\circ$-disjoint circuits over $(\cM_{A \rightarrow B}, \bowtie)$, it is (under standard complexity theoretic hypothesis) not in polynomial time if we only impose safety~\cite{DBLP:conf/focs/DyerFJ99}. We conjecture that these algorithmic advantages of $\circ$-disjoint set-circuits, generalise to other semigroupoids; we leave the exploration of this to future work.

Finally, one might think that decomposability, and also ($\circ$-)disjointness, imply our other main properties and hence yield tractability. Although this is true for $\NNF$-circuits, one can easily find examples of semigroupoids where disjointness implies neither unambiguity nor safeness. 

\begin{example} \label{ex:u_n_d}
	Consider the semigroup $(\{a,b\}, \cdot)$ of strings over the alphabet $\{a,b\}$ under concatenation. Consider the set-circuit $(a \circ a)$. Then this is $\circ$-unambiguous but not $\circ$-disjoint.
	On the other hand, the set-circuit $(ab \cup aba) \circ (bbb \cup abbb)$ is $\circ$-disjoint but not $\circ$-unambiguous. %
\end{example}

\begin{example}
	Consider the semigroupoids of mappings represented by smooth $\NNF$ circuits. Then the set-circuit $\{x \mapsto 1\} \bowtie \{x \mapsto 1\}$ is safe but it is not disjoint nor decomposable. On the other hand, consider multiplicative semigroupoid $(\bbZ_n \setminus \{0\}, *)$ with $n = 2 \cdot 3 \cdot 5$. Then $(2 * 3) * 5$ is a disjoint set-circuit, but it is not safe.  
\end{example}

As the previous examples show, disjointness and decomposability are syntactic properties of set-circuits, independent of $\circ$-unambiguity or safeness. Intuitively, whether $\circ$-disjointness implies $\circ$-unambiguity or safeness depends on the structure of the semigroupoid $(\Omega, \circ)$ and the allowed set of inputs $\Sigma$ to the circuit. The point is that the disjointness property limits the derivations the circuit can access, namely to those in which each element of $\Sigma$ occurs only once. If each possible output has a unique such derivation, then $\circ$-unambiguity is guaranteed, but not necessarily safeness.

%% file: sections/separation_new.tex
We have seen that imposing restrictions on set-circuits can improve their algorithmic tractability. However, doing this may reduce their succinctness. In order to understand this trade-off, we need to investigate the succinctness of set-circuits.
In this section, we initiate this investigation by lifting results from knowledge compilation to our more general setting. For this, we provide a way to compare the succinctness of different semigroupoids, allowing us to transfer lower bounds from one semigroupoid to another. Furthermore, in Appendix~\ref{ap:rect_lower_bound} we show how to generalise the rectangle lower bound technique, which has been influential in knowledge compilation since \cite{DBLP:conf/ijcai/BovaCMS16} (see e.g.~\cite{DBLP:conf/ijcai/BovaCMS16,DBLP:conf/lics/Capelli17,DBLP:conf/aaai/ColnetM22,DBLP:conf/uai/BeameL15}), to set-circuits. 

	Since we now mainly consider semigroupoids along with a set of inputs, we say that a set-circuit over a semigroupoid $(\Omega, \circ)$ with inputs from $\Lambda \subseteq \Omega$ is a set-circuit over $(\gen{\Lambda}, \circ)$. We now  define the notion of one semigroupoid being more succinct than another.
	Let $(\Omega_1, \circ_1)$ and $(\Omega_2, \circ_2)$ be semigroupoids and let $\Lambda_1  \subseteq \Omega_1$ and $\Lambda_2  \subseteq \Omega_2$.
	Then we say that $(\gen{\Lambda_1}, \circ_1)$ is \emph{at least as succinct} as  $(\gen{\Lambda_2}, \circ_2)$ if there exists a bijection $f \colon \Lambda_1 \to \Lambda_2$  such that for every pair $\{a_i\}_{i \in [r]}$, $\{b_i\}_{i \in [\ell]}$ of sequences over $\Sigma_1$ such that
 		$
 		f(a_1) \circ_2 \dots \circ_2 f(a_r) = f(b_1) \circ_2 \dots \circ_2 f(b_{\ell})
 		$
 		we have that 
 		$
 		a_1 \circ_1 \dots \circ_1  a_r = b_1 \circ_1 \dots \circ_1  b_{\ell}
 		$.
 		Here, we use the convention that if two products are undefined we say they are equal. Moreover, we also require that if $f(a_1) \circ_2 \dots \circ_2 f(a_r)$ is undefined then so is $a_1 \circ_1 \dots \circ_1 a_r$.  When this is the case, we write $(\gen{\Lambda_1}, \circ_1) \le (\gen{\Lambda_2}, \circ_2 )$ or $(\gen{\Lambda_1}, \circ_1) \le_f (\gen{\Lambda_2}, \circ_2 )$, where $f$ is witnessing the bijection. It is easy to verify that $\le$ is reflexive and transitive. The idea is that if $(\gen{\Lambda_1}, \circ_1) \le (\gen{\Lambda_2}, \circ_2)$, then size lower bounds on set-circuits over $(\Omega_1, \circ_1)$ with inputs from $\Lambda_1$ can be lifted to size lower bounds on set-circuits $(\Omega_2, \circ_2)$ with inputs from $\Lambda_2$. Before formalising this we make the definition more concrete via a few examples.

			\begin{example} \label{ex:CFG_least_succinct}
			Let $(\Omega, \circ)$ be any  semigroupoid and let $\Lambda \subseteq \Omega$. Let 
			$(\Lambda^{\ast}, \cdot)$ be the semigroup of strings over the alphabet $\Lambda$. Then $(\gen{\Lambda}, \circ) \leq_f (\Lambda^*, \cdot)$, where $f$ is the identity map. Intuitively, this example shows that set-circuits over strings (i.e., context-free grammars of finite languages) are the least succinct type of set-circuit (i.e., they form the free semigroup). 
			\end{example}

				\begin{example} \label{ex:less-succinct-than-DNNF}
			Let $A$ and $B$ be any non-empty sets and let $\setU = A \times B$. Consider the semigroupoids of mappings $(\cM_{A \rightarrow B}, \bowtie)$, of sets $(\allsets{\setU}, \Cup)$, of bags $(\allbags{\setU}, \cupbag)$, and of strings $(\setU^*, \cdot)$. Then:
\[
	(\gen{\{[a \mapsto b] \mid a \in A, b \in B\}}, \bowtie) \ \ \leq \ \  
	(\gen{\{\{u\} \mid u \in \setU\}}, \Cup) \  \ \leq \ \
	(\gen{\{\bag{u} \mid u \in \setU\}}, \cupbag)
 \ \ \leq \ \ 
	(\setU^+, \cdot)
\]
where $(\setU^+, \cdot)$ is the semigroup of non-empty strings over the alphabet $\setU$ under concatenation. This is witnessed by the maps $[a \mapsto b] \mapsto \{(a,b)\} \mapsto \bag{(a,b)} \mapsto (a,b)$. 
\end{example}

\begin{example}
For $n \in \bbN$, consider $(\bbZ_n \setminus \{0\}, \ast)$, the multiplicative semigroupoid of $\bbZ_n$ (Example~\ref{ex:integers-semigroupoid}), 
and $(\bbN, \cdot)$, the natural numbers under multiplication (Example~\ref{ex:integers}). Let $\Lambda_1 = \bbZ_n \setminus \{0\}$ and $\Lambda_2 = \set{p_1, \dots, p_n}$, where each $p_i$ is a distinct prime number. Then $(\bbZ_n, \ast) \le_f (\gen{\{p_1, \ldots, p_n\}}, \cdot)$, where $f$ maps $i$ to $p_i$ for all $i \in [n]$. Now suppose that 
$
 		f(a_1) \cdot \dots \cdot f(a_r) = f(b_1) \cdot \dots \cdot f(b_{\ell})
$
then we have that $\bag{a_1, \dots, a_r} = \bag{b_1, \dots, b_r}$ which also implies that 
$
 		a_1 \ast \dots \ast a_r = b_1 \ast \dots \ast b_{\ell}
 $
where recall we use the convention that two undefined products are equal. 
\end{example}
			
		To formalise the idea of transferring circuit bounds via $\leq$ we need a few more definitions. So fix $(\gen{\Lambda_1}, \circ_1) \le_f (\gen{\Lambda_2}, \circ_2 )$ and let $w = a_1 \circ_2 \ldots \circ_2 a_r  \in \langle \Sigma_2 \rangle $. Define $f^{-1}(w) = f^{-1}(a_1) \circ_1 \dots \circ_1 f^{-1}(a_r)$ if this product is defined. Although the decomposition of $w$ may not be unique, $f^{-1}(w)$ is independent of the chosen decomposition since $(\gen{\Lambda_1}, \circ_1) \le_f (\gen{\Lambda_2}, \circ_2 )$. If the product $f^{-1}(a_1) \circ_1 \dots \circ_1 f^{-1}(a_r)$ is not defined then we say $f^{-1}(w)$ is undefined.
		Then we extend this operation to subsets of $\langle \Lambda_2 \rangle$: if $S \subseteq \gen{\Lambda_2}$ then $f^{-1}(S) := \{f^{-1}(w) \, \mid \, w \in S \text { and }  f^{-1}(w) \text{ is defined}\}$.  Given a set-circuit $C$ over $(\Omega_1, \circ_1)$ with inputs in  $\Lambda_1$ we denote by $f(C)$ the set-circuit over $(\Omega_2, \circ_2)$ with inputs in $\Lambda_2$
	 obtained from $C$ by relabelling
	each input gate labelled $b \in \Lambda_1$ by $f(b)$ and
	each $\circ_1$-gate by $\circ_2$.
	Analogously, for a set-circuit $C$ over $(\Omega_2, \circ_2)$ with inputs
	in $\Lambda_2$, we define $f^{-1}(C)$ by relabelling the input
	gates according to $f^{-1}$ and the $\circ_2$-gates by
	$\circ_1$.
 		The next lemma justifies our succinctness~definition. 
\begin{restatable}{lemma}{lemmaSuccinctness}\label{lem:semigroupoid-succinctness}
Let $(\Omega_1,\circ_1)$ and
$(\Omega_2,\circ_2)$ be semigroupoids and let
$\Lambda_1 \subseteq \Omega_1$ and $\Lambda_2 \subseteq \Omega_2$.
Suppose $(\gen{\Lambda_1}, \circ_1) \leq_f (\gen{\Lambda_2}, \circ_2)$. 
Then for every set-circuit $C$ over $(\Omega_2,\circ_2)$ with inputs in $\Lambda_2$, we have:
\begin{enumerate}
	\item $S(f^{-1}(C)) = f^{-1}(S(C))$ and 
	$|f^{-1}(C)| = |C|$; 
	\item If $C$ is $\circ_2$-disjoint (resp.\
	$\cup$-disjoint), then $f^{-1}(C)$ is $\circ_1$-disjoint,
	(resp.\ $\cup$-disjoint); and
	\item If $|S(C)| = |f^{-1}(S(C))|$ and $C$ is safe,
	then $f^{-1}(C)$ is safe. Moreover, if $C$ is also
	unambiguous, then so is $f^{-1}(C)$.
\end{enumerate}  
\end{restatable}
 			
The lemma shows that if a set $S$ has a small set-circuit over $(\gen{\Lambda_2}, \circ_2)$ and $(\gen{\Lambda_1}, \circ_1) \le (\gen{\Lambda_2}, \circ_2)$, then $f^{-1}(S)$ has a small set-circuit over $(\gen{\Lambda_1}, \circ_1)$. By contraposition, this means we can transfer succinctness lower bounds for $(\gen{\Lambda_1}, \circ_1)$ for $f^{-1}(S)$ to succinctness lower bounds for $(\gen{\Lambda_2}, \circ_2)$ for~$S$. 
However, a naive application of this approach does not necessarily preserve the properties of~$C$, for example $C$ may be unambiguous and safe but $f^{-1}(C)$ may be neither. However, we can get around this via (3) by requiring that $|S(C)| = |f^{-1}(S(C))|$.
			
We can use these results to transfer lower bounds obtained in the context of knowledge compilation (i.e., over $(\Mp{X}{\set{0,1}}, \bowtie)$) to other semigroupoids. We illustrate this by showing that for certain semigroupoids, it is difficult to make a safe circuit $\circ$-disjoint. 
For this we use the following result of Bova, Capelli, Mengel and Slivovsky.

			\begin{theorem}[{\cite[Theorem 5]{DBLP:journals/corr/BovaCMS14}}] \label{thm:DNNF-vs-wDNNF}
				There exists a family of graphs $G_n = (V_n, E_n)$ such that every {\DNNF} for
				$
				F_n := \bigwedge_{\set{u,v} \in E_n} x_u \vee x_v
				$
				has size $2^{\Omega(n)}$.
			\end{theorem}

			Let $C_n$ be the following set-circuit over $(\Mp{X}{\set{0,1}}, \bowtie)$ with inputs $\Lambda_X = \{[x \mapsto 0], [x \mapsto 1] \mid x \in X\}$, where $X$ is an infinite set:
			\[
		 	\bowtie_{\set{u,v} \in E_n} (\{[x_u \mapsto 1]\} \cup \{[x_v \mapsto 1]\}).
			\]
			Let $P_n := S(C_n)$. Then $P_n$ consists of the partial maps from $X$ to one, whose domain $S$ is a vertex cover of $G_n$. Note that $C_n$ is safe, since all its inputs map to $1$, and has size $O(n)$. On the other hand, every safe and $\circ$-disjoint set-circuit over $(\Mp{X}{\set{0,1}}, \bowtie)$ with inputs $\Lambda_X$ computing $P_n$ has size~$2^{\Omega(n)}$. To see this, relabel such a circuit as in Example~\ref{ex:circuits} to form a {\DNNF} $\psi$. Then $|\psi| = |C_n|$ and the models of $\psi$ and it is easy to verify that $\psi \equiv F_n$. The claim follows by Theorem~\ref{thm:DNNF-vs-wDNNF}.
			Therefore, making a safe set-circuit $\circ$-disjoint may require an exponential size blow-up. 
			This corresponds to the fact that $F_n$ is a weakly decomposable {\NNF} of size $O(n)$, see \cite[Lemma 4]{DBLP:conf/kr/ColnetM21}. 
			We now lift this result to other semigroupoids using the machinery built up in this section. While doing this we also observe that the exact set of allowed inputs, often does not matter.
			
			\begin{restatable}{lemma}{lemmaDNNF}\label{lem:DNNF_lb_transfer}
				Let $(\Omega, \circ)$ be a semigroupoid and let $\Lambda \subseteq \Omega$. Let $X$ be an infinite set and suppose $(\gen{\Lambda_X}, \bowtie) \leq_f (\gen{\Lambda}, \circ)$. Further, let $T_n \subseteq \gen{\Lambda}$ be such that $f^{-1}(T_n) = P_n$ and $|T_n| = |P_n|$. Then every safe $\circ$-disjoint set-circuit over $(\Omega, \circ)$ with inputs in $\Lambda$ computing $T_n$ has size $2^{\Omega(n)}$.
			\end{restatable}

			This gives lower bounds for every semigroupoid above $(\Mp{X}{\set{0,1}}, \bowtie)$ in the sense of $\le$, see e.g. Example~\ref{ex:less-succinct-than-DNNF}. To obtain that imposing $\circ$-disjointness is hard, we also need an upper bound. Whether this is possible depends on the semigroupoid; for sets of sets it is easy.
			
			\begin{restatable}{corollary}{corSets}
					Let $\U = \setcond{a_{x,\delta}}{x \in X, \delta \in \set{0,1}}$ with $X$ infinite. Then there is a set $T_n \subseteq \allsets{\U}$ with a safe set-circuit of size $O(n)$ over $(\allsets{\U}, \Cup)$, but such that every safe $\Cup$-disjoint set-circuit over $(\allsets{\U}, \Cup)$ computing $T_n$ has size $2^{\Omega(n)}$.
			\end{restatable}

			Note that the same result holds for all semigroupoids lying between sets of mappings and sets of sets in terms of succinctness. By a very similar argument we can transfer the following important result from knowledge compilation.

			\begin{theorem}[\cite{DBLP:conf/ijcai/BovaCMS16}] \label{thm:dDNNFvsDNNF}
			For all sufficiently large $n$, there is a function $S_n \colon \set{0,1}^n \to \set{0,1}$ such that $S_n$ has a {\DNNF} of size $O(n^2)$ but every {\dDNNF} for $S_n$ has size $2^{\Omega(n)}$. 
			\end{theorem}

			Again we can transfer this to the semigroupoid of sets of sets; the proof is essentially the same as before. This shows that imposing unambiguity on a safe and $\circ$-disjoint set-circuit is hard in general.

			\begin{corollary}
			There is a set $\U$ such that for all sufficiently large $n$ there is a safe and $\circ$-disjoint set-circuit $C_n$ over $(\allsets{U}, \Cup )$ of size at least $n$ such that any equivalent safe, $\circ$-disjoint and unambiguous set-circuit over $(\allsets{U}, \Cup )$  has size $2^{\Omega(\sqrt{|C_n|})}$.
			\end{corollary}
			 
			If we want to generalise these sort of results to other semigroupoids we cannot rely only on transferring lower bounds from knowledge compilation, since many semigroupoids sets below $(\Mp{X}{\set{0,1}}, \bowtie)$ in terms of succinctness. Thus we need fresh techniques to prove lower bounds in these settings. In Appendices~\ref{ap:rect_lower_bound} and \ref{ap:making-disjoint-construction}, we generalise techniques from \emph{communication complexity}, which have been used to prove lower bounds in knowledge compilation, to our set-circuit setting. This allows us to prove lower bounds against certain subclasses of set-circuits, see Appendix~\ref{ap:toy-example-rectangle-lower-bound} for an example.  We leave a fuller exploration of the power of this technique to future work.

%% file: sections/concl.tex
In this work, we introduced the set-circuit framework to provide a unified perspective on factorised representations in databases. Through several examples, we justified the usefulness of set-circuits and initiated the study of several key questions, such as computational complexity, tractable classes, and the succinctness of set-circuits. However, this work leaves several open questions about set-circuits that are relevant to database systems. First, one could explore classes of semigroupoids with tractable computational problems. We provide some examples where this happens, but it would be interesting to identify general classes based on axioms over semigroupoids. It would be also relevant to study meaningful transformations that are tractable over set-circuits. Operations like union, intersection, or set difference over $\NNF$ circuits are well understood in knowledge compilation, and it would be interesting to study them in the context of set-circuits. Further, other properties of circuits in knowledge compilation, such as structuredness, are not explored here, and one would like to generalise them for set-circuits. Finally, we present our preliminary results on the succinctness of classes in set-circuits, but these require further study in other, more succinct~semigroupoids.

%% file: appendix/app-set-circuits.tex
One might wonder if we really need to work with semigroupoids or if we could make do with just semigroups. One reason for using semigroupoids is that it makes our setting more general and in particular allows us to capture the settings of factorised databases, Boolean {\NNF} circuits, among with other cases. 

We offer the following work-around to somehow who would prefer to work only with semigroups. The idea is to construct a semigroup from any semigroupoid $\cG = (\Omega, \circ)$ as follows. Let $\bot$ be a fresh symbol not occurring in $\Omega$. Then we define $\cG^{\bot} = (\Omega \cup \{\bot\}, \circ^{\bot})$, where for $a, b \in \Omega$ we define $a \circ \bot = \bot = \bot \circ a$ and
\[
a \circ^{\bot} b = \begin{cases}
a \circ b & a \circ b \textrm{ is defined} \\
\bot & \textrm{otherwise}.
\end{cases}
\]
It is easy to verify that $\cG^{\bot}$ is a semigroup. Therefore, we could always work with set-circuits over $\cG^{\bot}$ instead of over $\cG$. Note that we can convert every set-circuit over $\cG$ into a set-circuit over $\cG^{\bot}$ by relabelling every $\circ$ gate with $\circ^{\bot}$; let $C^{\bot}$ be the circuit resulting from applying this transformation to a set-circuit $C$ over $\cG$.

There is, however, a difference in semantics between $C$ and 
$C^{\bot}$. For example, if $C = a \circ b$ where $a \circ b$ 
is undefined then $C$ represents the empty-set whereas 
$C^{\bot}$ represents the set $\{\bot\}$. This also means that 
there can be set-circuits $C$ and $D$ over $\cG$ which are 
equivalent such that $C^{\bot}$ and $D^{\bot}$ are not 
equivalent as set-circuits over $\cG^{\bot}$. For example, if $D$ is the empty circuit then $D$ is equivalent to the circuit $C = a \circ b$ from above, but $C^{\bot}$ is not equivalent to $D^{\bot}$.
Depending on the 
scenario it may therefore be more natural to work with set-circuits over $\cG$ rather than $\cG^{\bot}$, e.g. if we are working with Boolean {\NNF} 
circuits (see Example~\ref{ex:circuits}).
Moreover, as we will see in Section~\ref{sec:classes}, semigroupoids will allows us to better understand the generalisation of classes of $\NNF$ circuits to set-circuits. 

Intuitively, the reason we may not want to work with $C^{\bot}$ is that having $\bot$ in the output is not very informative; it may be seen as a `boring' element. Indeed, inspired by Example~\ref{ex:integers-semigroupoid} we can also define a reverse of the above process. That is sometimes we may wish to go from a semigroup to a semigroupoid.
We can only define this operation if a semigroup $\cG = 
(\Omega, \circ)$ contains an absorbing element, which we denote by $\bot$. Recall that this is an element such that for 
all $a \in \Omega$, $a \circ \bot = \bot = \bot \circ a$. Then it is easy to see that if an absorbing element exists it is 
unique. We define $\cG^{\setminus \bot}:= (\Omega \setminus 
\{\bot\}, \circ^{\setminus \bot})$, where $\circ^{\setminus 
	\bot}$ is defined as follows. For $a, b \in \Omega\setminus \bot$:
	\[
	a \circ^{\setminus \bot} b = \begin{cases}
		a \circ b & a \circ b \neq \bot \\
		\textrm{undefined} & a \circ b = \bot
	\end{cases}
	\]
Then observe that $(\cG^{\bot})^{\setminus \bot} = \cG$ for all semigroupoids $\cG$. Moreover, if $\cG$ is a semigroup with an absorbing element then $(\cG^{\setminus \bot})^{\bot} = \cG$.

%% file: appendix/app-problems.tex
\subsection{Proof of Theorem~\ref{theo:emptyness}}

\theoEmptyness*

\subsubsection*{$\NonEmptyness(\{(\bbZ_n \setminus \{0\}, *)\}_{n \in \bbN})$ is in polynomial time (Example~\ref{ex:integers-semigroupoid})}
 Let $C$ be a $(\bbZ_n \setminus \{0\}, *)$-set-circuit for some $n \in \N$. 
Now note that $S(C) = \emptyset$ iff when we evaluate $C$ using ordinary (non-modular) multiplication every element of $S(C)$ is divisible by $n$. Equivalently, the greatest common factor of $n$ and all the numbers in $S(C)$ is equal to $n$. Therefore, to test if $S(C) = \emptyset$ we bottom up compute for each gate $g \in C$ the quantity $d(g)$ which we define to be the greatest common factor of $n$ and all elements of $S(C_g)$. If $S(C_g) = \emptyset$ we define $d(g):= n$.

This can be done trivially for the leaves in polylogarithmic time in $n$, using the well-known algorithms for computing the greatest common factor of two integers. If $g$ is a $\cup$-gate with children $c_1, c_2$ then $d(g)$ is the greatest common factor of $d(c_1)$ and $d(c_2)$. Finally, if $g$ is a $*$ gate then $d(g)$ is the greatest common factor of $n$ and $d(c_1)d(c_2)$. So at each gate we can compute $d(g)$ in polylogarithmic time in $n$.  Therefore,  $\NonEmptyness(\{(\bbZ_n \setminus \{0\}, *)\}_{n \in \bbN})$ is in polynomial time. \qed

\subsubsection*{$\NonEmptyness(\cM_{A \rightarrow B}, \bowtie)$ is $\NP$-hard for $|A| = \infty$ and $|B| \geq 2$ (Example~\ref{ex:factorized-db})}
Let $\phi$ be a smooth {\NNF} with variables $X$. Since $A$ is infinite we may assume w.l.o.g. that $X \subseteq A$. Moreover, since $|B| \ge 2$ we may assume w.l.o.g. that $\set{0,1} \subseteq B$. Therefore, by the relabelling construction described in Example~\ref{ex:circuits}, we can construct in polynomial time in $|\phi|$ the set-circuit $C_{\phi}$ over $(\cM_{A \rightarrow B}, \bowtie)$ representing the set of satisfying assignments to $\phi$. Then to test if $\phi$ is satisfiable it suffices to test if $S(C_{\phi})$ is non-empty. Since testing satisfiability is $\NP$-hard for smooth {\NNF} circuits~\cite{DBLP:journals/jair/DarwicheM02} it follows that $\NonEmptyness(\cM_{A \rightarrow B}, \bowtie)$ is $\NP$-hard.

\subsection{Proof of Theorem~\ref{theo:membership}}

\theoMembership*

\subsubsection*{Set of natural numbers (Example~\ref{ex:integers}): $(\bbN, \cdot)$}

We reduce from \problemname{1-in-3 SAT}, a standard {\NP}-complete problem where we are asked on input of a 3-{\CNF} $\phi$ on variables $X$ to determine if there is an assignment $\alpha \colon X \to \set{0,1}$ which satisfies exactly one literal in every clause of $\phi$. 

Suppose that $\phi$ has $m$ clauses and, for $i \in [m]$, let $p_i$ denote the $i$-th largest prime. We define for $x \in X$, $j \in \set{0,1}$, and $i \in [m]$:
\[
a_{x,j,i}:= \begin{cases}
	p_i & \text{setting $x$ to $j$ satisfies the $i$-th clause of $\phi$} \\
	1 & \text{otherwise.}
\end{cases}
\]
We then set $a_{x,j}:= \prod_{i \in [m]} a_{x,j,i}$. Now define the following set-circuit over $(\bbN, \cdot)$:
\[
C = C(\phi) := \prod_{x \in X} (a_{x,0} \cup a_{x,1}).
\]
Set $t:= \prod_{i \in [m]} p_i$. 
Then we claim that $t \in S(C)$ iff $\phi$ is a yes instance of \problemname{1-in-3 SAT}. This suffices to show that the  the {\NP}-hardness of $\Membership(\bbN, \cdot)$, since the instance $(C,t)$ of $\Membership(\bbN, \cdot)$ has size polynomial in $|\phi|$. In detail, this follows since $|C| = O(|X|) = O(|\phi|)$ and as it is well-know that $p_i = O(i\log(i))$~\cite{rosser1962approximate}, so that the binary representation of $t$ has size $O(m \log(m)) = O(|\phi| \log(|\phi|))$.

So suppose $t \in S(C)$. Then there exists an assignment $x \mapsto \delta_x$ such that $\prod_{x \in X} a_{x, \delta_x} = t$. Consider the $i$-th clause of $\phi$. Since $t$ is divisible by the prime $p_i$ it follows that one of the $a_{x, \delta_x}$ is divisible by $p_i$, which in turn implies that $a_{x,\delta_x,i} = p_i$ and so setting $x$ to $\delta_x$ satisfies clause $i$. Moreover, if some other literal in clause $i$ were satisfied by the assignment, then for some $y \neq x$ we have $a_{y, \delta_y}$ is divisible by $p_i$, which implies that $t$ is divisible by $p_i^2$, a contradiction. Therefore $x \mapsto \delta_x$ satisfies exactly one literal in every clause of $\phi$, as required. 

Conversely, suppose that $\phi$ is a yes-instance of \problemname{1-in-3 SAT} and let the assignment $x \mapsto \delta_x$ be a assignment that satisfies exactly one literal in every clause of $\phi$. We have that $\prod_{x \in X} a_{x, \delta_x} \in S(C)$ and it is easy to check that this product equals $t$. Thus $t \in S(C)$, as required.
\qed

\subsubsection*{Set of natural numbers (Example~\ref{ex:integers}): $(\bbN, +)$}

This follows from essentially the same reduction from \problemname{1-in-3 SAT} as for $(\bbN, \cdot)$, except now rather than using prime numbers we use $\setcond{10^{i-1}}{i \in [m]}$. 

In detail, let $\phi$ be an instance of \problemname{1-in-3 SAT} with $m$ clauses. We define for $x \in X$, $j \in \set{0,1}$, and $i \in [m]$:
\[
a_{x,j,i}:= \begin{cases}
	10^{i-1} & \text{setting $x$ to $j$ satisfies the $i$-th clause of $\phi$} \\
	1 & \text{otherwise.}
\end{cases}
\]
We then set $a_{x,j}:= \sum_{i \in [m]} a_{x,j,i}$. Now define the following set-circuit over $(\bbN, \cdot)$:
\[
C = C(\phi) := \sum_{x \in X} (a_{x,0} \cup a_{x,1}).
\]
Set $t:= \sum_{i \in [m]} 10^{i-1}$, this is in base 10 the $m$ digit number where every digit is a one.
Then we claim that $t \in S(C)$ iff $\phi$ is a yes instance of \problemname{1-in-3 SAT}. This suffices to show  the {\NP}-hardness of $\Membership(\bbN, +)$, since the instance $(C,t)$ of $\Membership(\bbN, +)$ has size polynomial in $|\phi|$. In detail, this follows since $|C| = O(|X|) = O(|\phi|)$ and  as the  binary representation of each of the inputs to $C$ as well as $t$ has length at most $m = O(|\phi|)$.

For the correctness of the reduction we first observe that if $y \in S(C)$ then $y = \sum_{x \in X} a_{x, \beta(x)}$ for some assignment $\beta$ to the variables $X$. Moreover, if the $i$-th digit of $y$ (base 10) is $\ell$, then $\ell$ literals in clause $i$ are satisfied by $\beta$ (this follows as there are only three $a_{x,j,i}$ which equal $10^{i-1}$ as each clause contains three literals). Moreover, this directly implies that $t \in S(C)$ iff $\phi$ is a yes-instance of \problemname{1-in-3 SAT}. 
\qed

\subsubsection*{The class of multiplicative semigroupoids of $\bbZ_n$ (Example~\ref{ex:integers-semigroupoid}): $(\bbZ_n \setminus \{0\}, *)_{n \in \N}$}
We reduce from \problemname{3-SAT}, using a similar construction as the previous two reductions. Let $\phi$ be a 3-{\CNF}  with $m$ clauses and variables $X$. 
Let $p_i$ denote the $i$-th smallest prime and let 
$N := \prod_{i =1}^{m+1} p_i$. 
Let $x$ be a variable of $\phi$, $j \in \set{0,1}$ and $i \in [m]$. If setting $x$ to $j$ satisfies the $i$-th clause of $\phi$ we pick $a_{x,j,i} \in \mathbb{Z}_N \setminus \set{0}$ so that 
\[
a_{x,j,i} \equiv 
\begin{cases}
	0 & \text{mod } p_i \\
	1 & \text{mod } p_{m+1}.
\end{cases}
\]
Such $a_{x,j,i}$ clearly exist, e.g. by the Chinese remainder theorem.  If setting $x$ to $j$ does not satisfy the $i$-th clause of $\phi$ we set $a_{x,j,i} = 1$.

Now consider the following set-circuit $C$ over $(\bbZ_N \setminus \{0\}, *)$:
\[
C = C(\phi) := *_{x \in X} (a_{x,0} \cup a_{x,1}).
\]
Note that by the Chinese remainder theorem there is a unique integer modulo $N$ which is equal to $0$ modulo $p_i$ for all $i \in [m]$ and is equal to $1$ modulo $p_{m+1}$. Let this integer be $t$; note that $t \neq 0$. The key idea is that testing if $t \in S(C)$ is equivalent to testing if $\phi$ is satisfiable. This clearly implies the {\NP}-hardness of $\Membership((\bbZ_n \setminus \{0\}, *)_{n \in \N})$.

So suppose that $t \in S(C)$. Then there exists a binary sequence $(\delta_x)_{x \in X}$ such that $\prod_{x \in X} a_{x,\delta_x} = t$ modulo $N$. Therefore, $\prod_{x \in X} a_{x, \delta_x}$ is equal to $0$ modulo $p_i$ for all $i \in [m]$. Therefore, some $a_{x, \delta_x} \equiv 0$ modulo $p_i$. Since all the $p_i$ are primes and so in particular co-prime it follows that $a_{x, \delta_x, i } \equiv 0$ modulo $p_i$ which means that setting $x$ to $\delta_x$ satisfies the clause $C_i$. Therefore, the assignment $x \mapsto \delta_x$ satisfies all clauses of $\phi$, i.e. $\phi$ is satisfiable.

Conversely, suppose that $t \not \in S(C)$. It suffices to show that every assignment $\delta \colon X \to \set{0,1}$ does not satisfy $\phi$. To make notation consistent with the above we write $\delta_x:= \delta(x)$. Consider $*_{x \in X} a_{x, \delta_x} \in S(C)$. Therefore, $P:=\prod_{x \in X} a_{x, \delta_x} \neq t$ modulo $N$. Moreover, note that since every $a_{x, \delta_x} \equiv 1$ modulo $p_{m+1}$ it follows that $P \equiv 1$ modulo $p_{m+1}$.
By the Chinese remainder theorem, we obtain that there is some $i \in [m]$ such that $P \not \equiv 0$ modulo $p_i$. In particular, $a_{x, \delta_x, i} \not \equiv 0$ modulo $p_i$ for all $x \in X$. Therefore, for all $x \in X$ setting $x$ to $\delta_x$ does not satisfy clause $i$; in other words clause $i$ is violated by $\delta$. The result follows. \qed

\subsubsection*{Semigroupoid of mappings (Example~\ref{ex:factorized-db}): $(\cM_{A \rightarrow B}, \bowtie)$ for $|A| = \infty$ and $|B| \geq 1$}

We reduce from the standard $\NP$-complete problem \problemname{Set Cover}. In this problem, given a finite set $U$, a set $S$ of subsets of $U$ whose union is $U$, and $k \in \N$, we ask is  there a subset $S' \subseteq S$ of size at most $k$ whose union is $U$. So let $(U,S, k)$ be an instance of \problemname{Set-Cover}. We construct an instance of $\Membership(\cM_{A \rightarrow B}, \bowtie)$ as follows.

Pick $b \in B$. Since $U$ is a finite set and $A$ is infinite, we may assume w.l.o.g. that $U \subseteq V$. Let $I_k$ be the set of subsets of $S$ of size at most $k$. We will construct a set-circuit $C$ over $(\cM_{A \rightarrow B}, \bowtie)$ such that 
\[
S(C):= \bigcup_{I \in I_k} \bigtimes_{s \in I} \bigtimes_{x \in s} \set{x \mapsto b}.
\] 
Let $f \colon S \to B$ be the constant function with $f(x) = b$ for all $x\in S$. Our idea is to then consider the $\Membership(\cM_{A \rightarrow B}, \bowtie)$ instance $(C,f)$ and argue that $(U,S,k) \mapsto (C,f)$ is a polynomial time reduction. 

For this first assume that we can construct such a $C$ in polynomial time. If $f \in S(C)$, then there is a subset $I$ of $S$ of size $k$ such that $f= \bigtimes_{s \in I} \bigtimes_{x \in s} \set{x \mapsto b}$. In particular, the domain of $f$ must be $S$ which implies that the union of all the sets in $I$ is $S$. So $(U,S,k)$ is a yes-instance of \problemname{Set Cover}. Conversely, it is easy to check that if $(U,S,k)$ is a yes-instance of \problemname{Set Cover} then $f \in S(C)$. So $(U,S,k) \mapsto (C,f)$ is a polynomial time reduction, as required.

It remains to show how to construct $C$.
Note that the naive circuit for $C$ has size $\Omega(|S|^k)$, since $|I_k| = |S|^k$. To get around this we deploy the power of $\times$-gates. The key point is that $I_k = I_{\lfloor k/2 \rfloor} \times I_{\lceil k/2 \rceil}$. Therefore, for $\ell \le k$ we compute circuits $C_{\ell}$ such that
\[
S(C_{\ell}):= \bigcup_{I \in I_{\ell}} \bigtimes_{s \in I} \bigtimes_{x \in s} \set{x \mapsto b}
\]
as follows.
For $\ell = 1$ it is easy to get a circuit of size $O(|S|)$. Then if we have defined $C_{\ell'}$ for all $\ell' < \ell$ we can define $C_{\ell} = C_{\lfloor \ell/2 \rfloor} \times C_{\lceil \ell/2 \rceil}$. It is therefore easy to see that $C:= C_k$ is such that $||C|| = O(2^{\log(k)} |S|) = O(k \cdot |S|)$. The result follows. \qed

\subsubsection*{Sets of sets where $\U$ is infinite (Example~\ref{ex:sets}): $(\allsets{\mathcal{U}}, \Cup)$}

Recall that if $|B| = 1$ then $(\cM_{A \rightarrow B}, \bowtie)$ is isomorphic to $(\allsets{\mathcal{U}}, \Cup)$. So, by the previous proof, this result follows. \qed

\subsubsection*{Sets of bags where $\U$ is infinite (Example~\ref{ex:bags}): $(\allbags{\setU}, \cupbag)$}

This is essentially the same proof as $(\cM_{A \rightarrow B}, \bowtie)$  except now we reduce from the \problemname{Exact-Cover} problem. This is a variant of \problemname{Set-Cover} where all sets in a solution are required to be disjoint. It is also {\NP}-hard. Formally, an input is a tuple $(U,S,k)$ consisting of a set $U$, a set $S$ of subsets of $U$, and $k \in \N$. It is a yes-instance if there is a subset $S'$ of $S$ whose disjoint union is $U$. 

In detail, we may assume w.l.o.g. that $U \subseteq \setU$. This time we let $I_k$ be the set of all subsets of $S$ of size at most $k$, which are all mutually disjoint (i.e. $I_k$ is the set of all candidate solutions). Given $(U,S,k)$ we can construct in polynomial time a set-circuit over  $(\allbags{\setU}, \cupbag)$ such that 
\[
S(C):=  \bigcup_{I \in I_k} \bigcupbag_{s \in I} \bigcupbag_{x \in s} \bag{s}.
\] 
We can do this using the same recursive construction as in the hardness proof for $(\cM_{A \rightarrow B}, \bowtie)$, except with our new definition of $I_k$ and replacing $\times$ with $\cupbag$. View the set $U$ as a bag where every element has multiplicity one. Then to complete the proof it suffices to show that $U \in S(C)$ iff $(U,S,k)$ is a yes instance of \problemname{Exact-Cover}.

So suppose that $U \in S(C)$. Then there is a subset $I$ of $S$ of size $k$ where are members are mutually disjoint, such that $U =  \bigcupbag_{s \in I} \bigcupbag_{x \in s} \bag{s}$. Therefore, the union of all sets in $I$ must be $U$, so $(U,S,k)$ is a yes-instance of \problemname{Exact Cover}. Conversely, suppose that $(U,S,k)$ is a yes-instance of exact cover. Then there is some $I \in I_k$ witnessing this. Since every set in $I_k$ is disjoint and the union of all these sets is $U$ it follows that $\bigcupbag_{s \in I} \bigcupbag_{x \in s} \bag{s} = U$ and so $U \in S(C)$, as required. \qed

\subsection{Proof of Proposition~\ref{prop:tractable}}

\propTractable*

\subsubsection*{Set of strings (Example~\ref{ex:grammars}): $(\Sigma^*, \cdot)$}
This holds because set-circuits over $(\Sigma^*, \cdot)$ correspond to context-free grammars. In slightly more detail, $\NonEmptyness(\Sigma^*, \cdot)$ is clearly easy since $(\Sigma^*, \cdot)$ is a semigroup, so only the empty circuit has an empty output. To solve $\Membership(\Sigma^*, \cdot)$ we apply the well-known CYK algorithm, see e.g. \cite{DBLP:books/daglib/0016921}.

\subsubsection*{Set of natural numbers in unary (Example~\ref{ex:integers}): $(\bbN, +)$.}
This results follows from the previous one, noticing that $(\N, +) \cong (\Sigma^{\ast}, \circ)$ when $|\Sigma| = 1$ and numbers in $\bbN$ are giving in unary.

\subsubsection*{Semigroupoid of mappings (Example~\ref{ex:factorized-db}): $(\cM_{A \rightarrow B}, \bowtie)$ for $|A| < \infty$}
Let $C$ be a set-circuit over $(\cM_{A \rightarrow B}, \bowtie)$ and let $f \in \cM_{A \rightarrow B}$. Then $|\dom(f)| \leq |A|$ and $|A|$ is a finite constant by assumption. The key is that this means there are at most $|A|$ input gates which can contribute to producing $f$ in the output of $C$. We use this to test if $f \in S(C)$ in polynomial time.

In detail, we go bottom up in the circuit and compute at each gate $g$ a set $S_f(g)$ which only stores the subset of $S(C)$ `relevant' to testing if $f \in S(C)$. This is defined as follows. If $g$ is an input gate labelled with $\{a \mapsto b\}$ then if $f(a) = b$, then $S_f(g) := \set{\{a \mapsto b\}}$, otherwise $S_f(g) = \emptyset$. If $g$ is an internal gate then 
\begin{align*}
	S_f(g):= \begin{cases}
		S_f(g_{\ell}) \cup S_f(g_r) & g \text{ is a $\cup$-gate} \\
		S_f(g_{\ell}) \bowtie S_f(g_r) & g \text{ is a $\bowtie$-gate.}
	\end{cases}
\end{align*} 
Clearly, $f \in S(C)$ iff $f \in S_f(C)$. Moreover, if $h \in S_f(g)$ for some gate $g$ of $C$, then $h$ is a restriction of $f$. But the number of restrictions of $f$ is $2^{|\dom(f)|}$ which is a constant. Therefore, $S_f(g)$ has constant size for all $g$. So we can compute $S_f(C)$ by going bottom-up in the circuit in time $O(|C|)$. The result follows. \qed 

\subsection{Proof of Lemma~\ref{lemma:vectors}}

\lemmaVectors*

  Let $C$ be a set-circuit over $(\Omega,\circ)$ and first assume that $k$ is finite. Relabel every input $x \in \Omega$ by the $k$-tuple where all entries are $x$, which we denote by $x^k$. Moreover, relabel all $\circ$-gates with $\circ^{k}$. Then the resulting set-circuit $C^k$ over $(\Omega^k, \circ^k)$  has an empty output iff $C$ has an empty output. Similarly, $x \in S(C)$ iff $x^k \in S(C^k)$.

  The case where $k = \infty$ is similar. Recall, that this semigroupoid is only defined if $(\Omega, \circ)$ has an identity element $e$. Then recall that $\Omega^{\infty}$ is defined to be the set of vectors with countably infinite length such that all but a finite number of the entries are $e$. Given $x\in \Omega$ define $x^{\infty} \in \Omega^{\infty}$ to be the countable infinity long vector whose first entry is $x$ and all other entries are $e$. Then relabel every input $x \in \Omega$ of $C$ by $x^{\infty}$ and all $\circ$-gates to $\circ^{\infty}$. Then the resulting circuit $C^{\infty}$ has an empty output iff $C$ has an empty output. Note that in our encoding of the elements of $\Omega^{\infty}$ we only record the non-$e$ entries so $|x^{\infty}| = O(|x|)$ for all $x \in \Omega$. Therefore, we can construct $C^{\infty}$ in polynomial time in the size of $C$ and the result follows.
  
\subsection{Proof of Lemma~\ref{lemma:counting}}

\lemmaCounting*

Let $C$ be a set-circuit over $(\Omega, \circ)$ and let $a \in \Omega$. Then consider the set-circuit $C \cup \set{a}$ over $(\Omega, \circ)$. If  $\problemname{Counting}(\Omega, \circ)$ can be solved in polynomial time then we can compute $|S(C \cup \set{a})|-|S(C)| $ in polynomial time. But this quantity is $0$ iff $a \in S(C)$ and the lemma follows. \qed

\subsection{Proof of Lemma~\ref{lemma:count-words}}

\lemmaCountWords*

We show $\#\textsc{P}$-hardness for $|\Sigma| = 1$. This then easily implies hardness for $|\Sigma|>1$. We use that if $|\Sigma| = 1$ then $(\Sigma^{\ast}, \cdot)$ is isomorphic to $(\N, +)$ where the integers $n \in \N$ are encoded in unary (rather than the usual binary). We therefore do the proof in this semigroup. 

We reduce from \problemname{\#DNF}, the problem of counting the solutions to a DNF, which is a standard $\# \textsc{P}$-hard problem. For this let $\phi = \bigvee_{i \in [m]} C_i$ be a DNF on variable set $X = \set{x_1, \dots, x_{n}}$, where each $C_i$ is a term (i.e. a conjunction of literals). Our key idea is to associate assignments to $X$ with natural numbers and then to build an set-circuit over $(\N, +)$ computing exactly the numbers encoding satisfying assignments to $\phi$.

To this end
for an assignment $\alpha \colon X \to \set{0,1}$ we associate the number $\langle \alpha \rangle$ to be the $n$-digit binary number whose $i$-th digit is $1$ if $\alpha(x_i) = 1$
and $0$ if $\alpha(x_i) = 0$. That is we set
\[
\langle \alpha \rangle = \sum_{i=1}^{n}  \alpha(x_{i}) 2^{i-1}.
\]
This ensures that  $\langle \alpha \rangle \neq \langle \beta \rangle$ for $\alpha \neq \beta$. Then checking if $\alpha$ satisfies term $C_i$ is equivalent to looking at all of the digits of $\langle \alpha \rangle$ corresponding to variables of $C_i$ and checking that they have the appropriate value. We show we can encode this check into a set-circuit. We have to overcome the fact that we cannot have an input labelled with $2^n$, since we are encoding natural numbers in unary.

To this end, for $i \in [n-1]$, we define a set-circuit $\langle x_i \rangle$ such that $S(\langle x_i \rangle) = \{2^{i}\}$. For $i=1$, this consists of a single input gate labelled with $1$. Then for $i>1$, we construct $\langle x_i \rangle$ from $\langle x_{i-1} \rangle$, by adding two wires from the output gate of $\langle x_i \rangle$ to a fresh $+$-gate. It follows that $||\langle x_i \rangle || = O(i)$.

Now for a term $C_i$ we define $\langle C_i \rangle$ to be the sum of $\langle x_i \rangle$ such that $x_i$ occurs positively in $C_i$. Let $Y_i$ be the variables of $X$ which do \textbf{not} occur in $C_i$. Then the following set-circuit over $(\N, +)$ accepts exactly those encodings of assignments satisfying the term $C_i$:
\[
D_i := \langle C_i \rangle  + \sum_{x \in Y_i} \left( \langle x \rangle \cup 0 \right).
\]
Finally, we set $C = \bigcup_{i \in [m]} D_i$. It remains to show that $||C||$ is polynomial in the size of $\phi$. Note that all of the inputs to the circuit are either labelled with 0 or 1. Moreover, each $D_i$ has $O(n)$ gates. Therefore, we obtain that $\|C\| = O(m \cdot n)$ and the result follows. \qed

%% file: appendix/app-classes.tex
\subsection{Proof of Lemma~\ref{lem:unambiguous_then_unique_certificates}}

\lemmaUniqueCertificates*

\begin{proof}
	Observe, that $F(C)$ -- the unfolding of $C$ -- is safe iff $C$ is safe and that $F(C)$ is unambiguous iff $C$ is unambiguous. Moreover, the certificates of $F(C)$ are the same as the certificates of $C$. Formally, these claims follow via simple inductions. We may therefore carry out the proof on $F(C)$ rather than $C$. This is useful as then certificates of $F(C)$ are subcircuits of $F$.

	So suppose $C$ is an unambiguous set-circuit and let $F= F(C)$ be its unfolding. We prove by induction on $|F|$ that every $a \in S(F) = S(C)$ has a unique certificate.
	 The base case $|F| = 1$ is trivial. Now suppose $|F|>1$ and let $a \in S(F)$. Since $|F|>1$, it follows that the output gate $s$ of $F$ is either a $\cup$-gate or a $\circ$-gate.

	 Suppose $s$ is a $\cup$-gate. Then $s$ is $\cup$-unambiguous so $a$ occurs in exactly one of $S(F_{s_{\ell}})$ and $S(F_{s_{r}})$. Suppose w.l.o.g.\! it occurs in $S(F_{s_{\ell}})$. Then, by the induction hypothesis, there is a unique certificate $T$ of $a$ in $F_{s_{\ell}}$. Let $T'$ be a certificate of $a$ in $C$. Then $T'$ contains $s$ and exactly one of the incoming wires to $s$. If that wire goes to $s_r$, then $a$ is not in the output of $T'$, so $T'$ contains the wire from $s$ to $s_{\ell}$. Moreover, the subcircuit of $T'$ rooted at $s_{\ell}$ must be a certificate for $a$ in $F_{s_{\ell}}$. But since $T$ is the unique such certificate, this implies there is a unique certificate of $a$ in $F$.
	
	Similarly, if $s$ is a $\circ$-unambiguous then by $\circ$-uniqueness there exists a unique pair $(b,c)$ with $b \in S(F_{\ell})$ and $c \in S(F_r)$ such that $a = b \circ c$. Then by the induction hypothesis $b$ has a unique certificate in $F_{\ell}$ and $c$ has a unique certificate in $F_r$. This implies that there is a unique certificate for $a$ in $F$.
	
	For the converse, let $C$ be safe set-circuit such that every $a \in S(C)$ has a unique certificate. Then the unfolding $F = F(C)$ of $C$ also has this property. To show that $C$ is unambiguous, it is enough to show that $F$ is unambiguous. We show this by induction on $|F|$. 
	 The base case $|F|=1$ is trivial, so suppose $|F| >1$. Let $g$ be a non-output gate in $F$, so that $|F_g| < |F|$. 

	\begin{claim}
	Every $b \in S(F_g)$ has a unique certificate.
	\end{claim}

	\begin{claimproof}
	Suppose for a contradiction that $b$ has two certificates $T_1, T_2$ in $F_g$. Then there is a certificate $T$ of $F$ containing $T_1$ as a subcircuit. Since $F$ is safe $S(T) = \set{a_T}$ for some $a_T \in S(C)$.
	 But now consider the subcircuit $T'$ of $F$ formed from $T$ by replacing $T_1$ with $T_2$. Then $T'$ is also a certificate of $F$ and since $T_1$ and $T_2$ are both certificates of $b$, it follows that $T'$ is a certificate of $a_T$. This is a contradiction to the assumption that every $a \in S(F)$ has a unique certificate.
	\end{claimproof}
	
	By the claim and the induction hypothesis, every non-output gate of $F$ is unambiguous. So it only remains to show that the output gate $s$ of $F$ is unambiguous.
	
	 Suppose for a contradiction that this is not the case. Since $|F|>1$, we know $s$ is either a $\cup$-gate or a $\circ$-gate. If $g$ is a $\cup$-gate, then there exists some $a \in S(F_{s_{\ell}}) \cap S(F_{s_{r}})$. Let $T$ be the certificate for $a$ in $F_{s_{\ell}}$ and $T'$ the certificate for $a$ in $F_{s_{r}}$. Then by attaching the output gate of each of these certificates to $s$ we obtain two distinct certificates for $a$ in $F$, a contradiction.
	 
	 If instead $s$ is a $\circ$-gate, then there exist
    $b_1,b_2 \in S(F_{s_\ell})$ and $c_1,c_2 \in S(F_{s_r})$ such that
	 $b_1 \circ c_1 = b_2 \circ c_2:= a$, but either $b_1 \neq b_2$ or $c_1 \neq c_2$. For $i \in [2]$, let $T_i$ be a certificate for $x_i$
    in $F_{s_\ell}$ and $T_i'$ a certificate for $c_i$
    in $F_{s_r}$. Since $F_{s_\ell}$ and $F_{s_r}$ are
    disjoint, we can form a certificate $\hat{T}_i$ for
    $a$ in $F$ by taking $T_i$ and $T_i'$ and connecting
    their output gates to $s$.
    Since either $b_1 \neq b_2$ or $c_1 \neq c_2$,
    we have either $T_1 \neq T_2$ or $T_1' \neq T_2'$.
    This implies that $\hat{T}_1 \neq \hat{T}_2$,
    contradicting the assumption that $a$ has a unique
    certificate in $F$.
\end{proof}

\subsection{Proof of Theorem~\ref{theo:safe+unambiguous-then-counting}}

\theoCounting*

\begin{proof}
	We compute $|S(C)|$ by going bottom up in the circuit and computing $|S(C_g)|$ for all gates $g$ of $C$. If $g$ is an input gate then trivially $|S(C_g)| = 1$. Otherwise, since $C$ is safe and unambiguous:
	\[
	|S(C_g)| = \begin{cases}
		|S(C_{g_{\ell}})| + |S(C_{g_{r}})|  & g \textit{ is a $\cup$-gate,}  \\
		|S(C_{g_{\ell}})| \cdot |S(C_{g_{r}})| & g \textit{ is a $\circ$-gate.} 
	\end{cases}
	\]
	Since at each stage we add/multiply two numbers which add/multiply to at most $|S(C)|$ this process runs in time $O(|C| \cdot \log(|S(C)|) \cdot \log(\log(|S(C)|)))$. Here we use that we can add two $n$-bit integers in time $O(n)$ and multiply two $n$-bit integers in time $O(n \log(n))$. 
\end{proof}

\subsection{Proof of Proposition~\ref{prop:not-unambiguous-or-safe-intractable-counting-factorised}}

\propNoCounting*

\begin{proof}
We first claim that \problemname{Counting-Bounded}($\cM_{A \rightarrow B}$) is polynomial time equivalent to \problemname{Counting}($\cM_{A \rightarrow B}$). To see this let $C$ be an instance of \problemname{Counting}($\cM_{A \rightarrow B}$). Then at most $|C|$ elements of $A$ or $B$ occur in labels of inputs to $C$. Therefore, $|S(C)| \le |C|^{|C|} \leq 2^{|C|\cdot \log(|C|)}$. So the  \problemname{Counting-Bounded}($\cM_{A \rightarrow B}$) instance $(C, 2^{|C|\cdot \log(|C|)})$ has output $|S(C)|$ and the input size is $O(|C|\cdot \log(|C|))$, which implies the claim. Therefore in the rest of this proof it suffices to just consider regular~counting.

We next show that \problemname{Counting($\mathsf{C_{\operatorname{unamb}}}$)} is $\#P$-hard. We reduce from counting the satisfying assignments of a $\CNF$ formula $\phi$. Without loss of generality we may assume that the variables of $\phi$ are contained in $A$. The key trick is to re-write each clause $\gamma$ as a decision chain i.e.\! we rewrite $\gamma = \bigvee_{i \in [\ell]} \ell_i$ as
\[
\bigvee_{i \in [\ell]} \left(\ell_i \wedge \bigwedge_{j \in [i-1]} \neg \ell_j   \right), 
\]
 where each $\ell_i$ is a literal. For example we rewrite $(x \vee \neg y ) \equiv (x \vee (\neg y  \wedge \neg x))$. This transformation can clearly be carried out in polynomial time and creates a deterministic $\NNF$ $\phi'$. Then we transform $\phi'$ into a smooth deterministic $\NNF$ $\psi$, which, as we have already noted, can be done in polynomial time \cite{DBLP:journals/jair/DarwicheM02, DBLP:conf/nips/ShihBBA19}. 
 These transformations only lead to a polynomial size blow-up. Then we use the relabelling described in Example~\ref{ex:circuits} to convert $\psi$ into an unambiguous set-circuit $C_{\psi}$ over 
 $(\cM_{A \rightarrow B}, \bowtie)$ where we use that $|B| \geq 2$ (i.e., we have two values in $B$ to represent $0$ and $1$).
 Moreover, $|S(C_{\psi})|$ is equal to the number of satisfying assignments of $\psi$ which is equal to the number of satisfying assignments of $\phi$. 
 Therefore, since counting the number of satisfying assignments of a $\CNF$ formula is $\#P$-hard so is \problemname{Counting($\mathsf{C_{\operatorname{unamb}}}$)}.

Finally, \problemname{Counting($\mathsf{C_{\operatorname{safe}}}$)} is $\#P$-hard as counting the satisfying assignments of a smooth {\DNNF} circuit is $\# P$-hard \cite{DBLP:journals/jair/DarwicheM02}. In detail, if we take a smooth {\DNNF} $\phi$ and apply the transformation from Example~\ref{ex:circuits}, then in linear time we obtain a set-circuit over $(\cM_{A \rightarrow B},\bowtie)$. Moreover, this circuit is safe since $\phi$ is decomposable. The result follows.
\end{proof}

\subsection{Enumeration over safe unambiguous set-circuits} \label{app-sec:enumeration}

In this section, we provide results on another important task in database theory: enumeration. 
Recall, that here we measure complexity in terms of the preprocessing time and the maximum delay between outputs. 

In fact, rather than enumerating elements of $S(C)$ we will first study the task of enumerating representations of each element of $S(C)$ as set-circuits. Formally, we want to enumerate a sequence $(C_i)_{i \in |S(C)|}$ of certificates of $C$ such that $|S(C_i)| = 1$ and $S(C_i) \cap S(C_j) = \emptyset$ for all $i \neq j$.
This implies that the union of all the $S(C_i)$ is $S(C)$. We call the sequence $(C_i)_{i \in |S(C)|}$ a \emph{certificate enumeration of~$S(C)$.} 
The reason for studying this problem, is that it allows us to abstract away from the complexity of computing $\circ$ and of the size of the representation of semigroupoid elements. Thus it is a `semigroupoid-independent' model for enumeration.
Note that, by Lemma~\ref{lem:unambiguous_then_unique_certificates}, if $C$ is safe and unambiguous, then to obtain a certificate enumeration of $S(C)$ it suffices to enumerate all certificates of $C$. This leads to a simple enumeration algorithm, where intuitively we do depth-first search to find certificates in $F(C)$. The only slight complication is that we never explicitly compute $F(C)$ during the algorithm.

\algnewcommand{\Input}{\item[\textbf{Input:}]}

\begin{algorithm}
	\caption{Certificate enumeration of a safe unambiguous set-circuit over $(\Omega, \circ)$}
	\label{alg:enumerate-naive}
	\begin{algorithmic}[1]
		\Input A safe unambiguous set-circuit $C$ over $(\Omega, \circ)$
		and a partial certificate $T$ of $C$.
		\Procedure{Enu-Cert}{$C,T$}
		\If{$T$ is a certificate of $C$}
		\State \textbf{output} $T$
		\Else
		\State Choose a non-input gate $g$ that is a leaf of $T$
		\If{$g$ is a $\cup$-gate}
		\State \Call{Enu-Cert}{$C,T+(g_{\ell},g)$}
		\State \Call{Enu-Cert}{$C,T+(g_r,g)$}
		\ElsIf{$g$ is a $\circ$-gate}
		\State \Call{Enu-Cert}{$C,T+((g_{\ell}, g_r), g)$}
		\EndIf
		\EndIf
		\EndProcedure
	\end{algorithmic}
\end{algorithm}

\begin{lemma} \label{lem:cert-enum-safe+unambiguous}
	Let $C$ be a safe and unambiguous set-circuit. Then we can perform a certificate enumeration of $S(C)$ with no preprocessing and output-linear delay; i.e. if $T_i$ is the $i$-th output in our enumeration we have delay $O(|T_i|)$ between the output of $T_{i-1}$ and the output of $T_i$.
\end{lemma}

\begin{proof}
	Recall, that certificates of $C$ are subcircuits of the unfolding $F(C)$ of $C$, satisfying certain properties. We do not explicitly construct $F(C)$ during the algorithm, but instead construct each certificate directly using $C$. For this we need the notion of a \emph{partial certificate of $C$}, which is defined exactly as a certificate of $C$ except that we may have non-input gates as leaves (so $\cup$-gates may have either zero or one input and $\circ$-gates either zero or two inputs). We also label each gate of each (partial) certificate $T$, with the corresponding gate in $C$. Note therefore, that multiple gates in $T$ may be labelled with the same gate of $C$ (when multiple copies of a gate $g$ are made in $F(C)$). 
	
	The idea is to enumerate the certificates of $C$ in a depth-first manner, maintaining a partial certificate at each point. When we in fact have a (full) certificate, we output it and backtrack.  We formalise the recursive idea in Algorithm~\ref{alg:enumerate-naive} via the procedure $\Call{Enu-Cert}{C,T}$ which we now~explain. 
	
	The procedure takes two inputs, a set-circuit $C$ and a partial certificate $T$ of $C$. The crucial point of the algorithm is that at each stage we maintain a partial certificate which we extend until we reach a full certificate. For this we need the following notation. Given a non-input leaf $g$ of a partial certificate $T$, we -- slightly abusing notation -- let $g_\ell$ and $g_r$ denote fresh gates labelled by the left and right inputs of the gate labelling $g$, respectively. We write $T+(g_\ell,g)$ for the partial certificate obtained from $T$ by adding $g_\ell$ and a wire from $g_\ell$ to $g$, and define $T+(g_r,g)$ analogously. Similarly, we write $T+((g_\ell,g_r),g)$ for the partial certificate obtained by adding both gates and their corresponding wires.
	
	We show that $\Call{Enu-Cert}{C,T}$ enumerates all certificates of $C$ containing $T$ as a subcircuit. Assuming this claim, we can perform our certificate enumeration by running 
	$\Call{Enu-Cert}{C,T_s}$, where $T_s$ is the partial certificate of $C$ containing only the output gate $s$.
	This follows as $C$ is safe and unambiguous so it suffices to enumerate all certificates of $C$. Moreover, every certificate of $C$ contains $s$, so every certificate extends $T_s$.  
	
	To show that the procedure behaves as expected, we induct bottom up in the recursive tree. So consider $\Call{Enu-Cert}{C,T}$. If this call occurs at the leaf of the recursion tree, then $T$ is a certificate of $C$ and so by line 3 we output $T$. Since the only certificate of $C$ extending $T$ is $T$ itself, this call satisfies the invariant. Otherwise, $\Call{Enu-Cert}{C,T}$ does not occur at a leaf of the recursion tree so there is a non-input gate $g$ that is a leaf of $T$. If $g$ is a $\cup$-gate, then by lines 7-8 we run \Call{Enu-Cert}{$C,T+(g_{\ell},g)$} and \Call{Enu-Cert}{$C,T+(g_r,g)$}. By the induction hypothesis the first of these calls enumerates all certificates of $C$ extending $T+(g_{\ell},g)$ and the second call enumerates all certificates of $C$ extending $T+(g_r,g)$. By the definition of a certificate the invariant is maintained. The $\circ$-case is similar.
	
	It remains to analyse the delay of the algorithm. Within each recursive call which does not output a certificate we add either one or two wires to our current partial certificate, which can be done in constant time.
	To produce the first output $T_1$ the algorithm makes at most $|T_1|$ recursive calls, so this takes time $O(|T_1|)$. Now suppose that the algorithm has just produced $T_i$, its $i$-th output. Then to produce $T_{i+1}$ it first needs to `backtrack' and then make at most $|T_{i+1}|$ recursive calls. Note that we always back-track to some partial certificate which is a sub-circuit of $T_i$, so on a naive implementation the delay is $O(|T_i| + |T_{i+1}|)$. But we can obtain output-linear delay by a simple trick: before outputting $T_i$ we first do the backtracking. The result follows.
\end{proof}

So if we impose safeness and unambiguity we obtain an optimal algorithm for certificate enumeration; we have no pre-processing and we require output-linear delay to even write down each output of the enumeration.

If we want to turn Algorithm~\ref{alg:enumerate-naive} into a regular enumeration algorithm for $S(C)$ there is an obvious approach. Rather than outputting a certificate $T$ in line 3 we instead output $S(T)$. This can be computed by going bottom up in $T$. The time this takes will depend on the complexity of the semigroupoid operation. Even if each semigroup operation is cheap, if we measure the time for this in terms of $|x_T|$, then the overall process may be very expensive as $|x_T|$ may be small even though big intermediate terms were computed in the bottom up computation.

Note that for context free grammars and deterministic {\ctc}s, efficient enumeration algorithms are known~\cite{DBLP:journals/actaC/Domosi00,DBLP:conf/icalp/AmarilliBJM17,DBLP:journals/tods/MunozR24}. We next attempt to generalise the common property that makes this possible, as follows.
We say that a semigroupoid $(\Omega, \circ)$ has \emph{proportional representations} if for all $x, y_1, \dots, y_{\ell} \in \Sigma$ whenever $x = y_1 \circ \dots \circ y_{\ell}$ then $\sum_{i=1}^{\ell} |y_i| \le p(|x|)$, for some polynomial $p$. If $p$ is linear we say we have \emph{linear representations.} It is easy to see that (for example):
\begin{itemize}
	\item the semigroupoid of mapping $(\cM_{A \rightarrow B}, \bowtie)$, the multiplicative semigroup $(\N \setminus \{0,1\}, \cdot)$, and the semigroupoid of non-empty words under concatenation $(\Sigma^+, \cdot)$, all have linear representations
	\item On the other hand, the additive semigroup $(\N, +)$, the multiplicative semigroupoid
	$(\bbZ_n \setminus \{0\}, *)$, and the semigroup of sets
	$(\allsets{\mathcal{U}}, \Cup)$ do not have proportional
	representations.
\end{itemize} 
a
To see why this property is useful, suppose we are working in a semigroupoid which has proportional representations and let $T$ be a certificate which does \emph{not} contain any $\cup$-gates. Then evaluating $T$ bottom up is the same as evaluating some product $y_1 \circ \dots \circ y_{\ell} = x_T$. So we know that $\sum_{i=1}^{\ell} |y_i| = |x_T|^{O(1)}$. Therefore, as long as $\circ$ is a polynomial time operation, we can certainly compute $x_T$ in time $\poly(|x_T|)$. 
Thus the only remaining barrier to  an efficient enumeration algorithm is that certificates could contain many $\cup$-gates. The usual way to get around this is by preprocessing the circuit in some way, for specific examples of this see~\cite{DBLP:conf/icalp/AmarilliBJM17,DBLP:journals/tods/MunozR24} for sophisticated approaches to this. For the purposes of this paper we use a more naive preprocessing technique to obtain the following.

\begin{lemma} \label{lem:enum-proportional+}
	Let $(\Omega, \circ)$ be a semigroupoid which has proportional representations and where $\circ$ is polynomial time computable. Then if $C$ is a safe and unambiguous set-circuit over $(\Omega, \circ)$, then we can enumerate $S(C)$ with $O(|C|^2)$-preprocessing and output-polynomial delay. Moreover, if $(\Omega, \circ)$ has linear representations and
	every derivations $y_1 \circ \dots y_{\ell}$ can be computed in time $O(|x|)$ where $x= y_1 \circ \dots y_{\ell}$, then we can achieve output-linear delay; we say that $\circ$ is strongly linear.
\end{lemma}

\begin{proof}
	We first pre-process $C$ to obtain an equivalent circuit $C'$ where no child of a $\cup$-gate is a $\cup$-gate. In fact, the $\cup$-gates of $C'$ may have fan-in greater than two so technically it is not a set-circuit under our definitions. However, it is easy to extend everything we have done to higher fan-in circuits and so we do this for the purposes of this proof. 
	
	To obtain $C'$ we repeatedly apply the following procedure:
	\begin{enumerate}
		\item Choose a pair of $\cup$-gate $g$ and $p$ such that $g$ is a child of $p$. 
		\item Connect all children of $g$ to $p$. 
		\item Delete a wire from $g$ to $p$.  
		\item Remove any gates which do not a directed path to the output gate.
	\end{enumerate}
	It is easy to see that this procedure does not change the output of the circuit and that it also preserves safety and unambiguity. Once we have $C'$ we run Algorithm~\ref{alg:enumerate-naive} on it except:
	\begin{itemize}
		\item in the $\cup$-gate case (line 6) we now have one recursive call for each child of $g$ (there may now be more than two) and
		\item in line 3 rather than outputting $T$ we output $x_T$ which we compute from $T$ by going bottom up in the circuit.
	\end{itemize}
	Correctness of this modified algorithm follows from Lemma~\ref{lem:cert-enum-safe+unambiguous}. For the complexity, constructing $C'$ takes time $O(|C|^2)$, since we do not add any gates compared to $C$ (only wires). The delay to output the $i$-th item in the enumeration $x_i$ computed from a certificate $T_i$ is dominated by the time needed to evaluate $T_i$. As $(\Omega, \circ)$ has proportional representations and $\circ$ is polynomial time computable, we clearly get delay polynomial in $|x_i|$. Finally, if $\circ$ is strongly linear, we can evaluate $T_i$ in time $O(|T_i|)$ so the result follows.
\end{proof}

Since, both $\cdot$ and $\bowtie$ are strongly linear we obtain output linear delay algorithms for unambiguous context free grammars computing a finite language and safe and unambiguous set-circuits over $(\cM_{A \rightarrow B}, \bowtie)$, recovering results from the literature~\cite{DBLP:conf/icdt/OlteanuZ12,DBLP:journals/actaC/Domosi00,DBLP:journals/jair/DarwicheM02} in a unified framework. Note that algorithms with more efficient pre-processing are known  in both of these settings (see e.g. \cite{DBLP:conf/icalp/AmarilliBJM17,DBLP:journals/tods/MunozR24}); we leave the task of trying to generalise these more efficient pre-processing routines to future work.
We also leave open the question of whether the conditions of Lemma~\ref{lem:enum-proportional+} are necessary to achieve tractable enumeration.

%% file: appendix/app-succinctness.tex
\lemmaSuccinctness*
 			
 			\begin{proof}
			(1) By construction, $f$ induces a bijection $T \mapsto f^{-1}(T)$ between the certificates of $C$ and the certificates of $f^{-1}(C)$. Moreover, if $f(T)$ is empty, then so is $f^{-1}(T)$ and if $S(f^{-1}(T))$ is non-empty then its unique element is $f^{-1}(w_T)$. Therefore,  $S(f^{-1}(T)) = f^{-1}(S(T))$ for every certificate $T$ of $C$. Since the output of a set-circuit is the union of the outputs of all its certificates, we obtain that
			\[
			S(f^{-1}(C)) = \setcond{f^{-1}(w_T)}{T \text{ is a certificate of $C$ such that $f^{-1}(w_T)$ is defined}} = f^{-1}(S(C)).
			\]
			Moreover, by construction clearly $|f^{-1}(C)| = |C|$. 
\medskip

			\noindent (2) It follows immediately, since  $\circ/\cup$-disjointness are purely syntactic properties and as $f$ is a bijection on the labels to input gates.

			\medskip
			\noindent(3) Assume that $|S(C)| = |f^{-1}(S(C))|$ and that $C$ is safe. 
			Then $S(T)$ is non-empty for every certificate $T$ of $C$. Moreover, we know that if $w_T = w_{T'}$, then $f^{-1}(w_T) = f^{-1}(w_{T'})$ for all certificates $T,T'$ of $C$. Therefore, as $|S(C)| = |f^{-1}(S(C))|$, we must have that $S(f^{-1}(T))$ is non-empty for all certificates $T$ of $C$. Since these are exactly the certificates of $f^{-1}(C)$, it follows that $f^{-1}(C)$ is safe. 

			Finally, assume that $C$ is additionally unambiguous. Then by Lemma~\ref{lem:unambiguous_then_unique_certificates}, $|S(C)|$ is exactly the number of distinct certificates of $C$. But this is also exactly the number of certificates of $f^{-1}(C)$. Therefore, as $|S(C)| = |f^{-1}(S(C))| = |S(f^{-1}(C))|$ there is a bijection between the certificates of $f^{-1}(C)$ and the elements in $S(f^{-1}(C))$. By  applying Lemma~\ref{lem:unambiguous_then_unique_certificates} again, this implies that $C$ is safe and unambiguous.
 			\end{proof}
 			
 \lemmaDNNF*
 
 \begin{proof}
 	Let $C$ be a safe and $\circ$-disjoint set-circuit over $(\gen{\Lambda}, \circ)$ computing $T_n$. Then by Lemma~\ref{lem:semigroupoid-succinctness}, $f^{-1}(C)$ is a safe and $\circ$-disjoint set-circuit over $(\gen{\Lambda_X}, \bowtie)$ computing  $f^{-1}(T_n) = P_n$. Moreover, $|f^{-1}(C)| = |C|$, so by Theorem~\ref{thm:DNNF-vs-wDNNF} $|C| = 2^{\Omega(n)}$.
 \end{proof}
 
\corSets*
 
 \begin{proof}
 	Let $f([x \mapsto \delta]) = \set{a_{x,\delta}}$. Then
 	$(\gen{\Lambda_X}, \bowtie)) \le_f (\gen{\setcond{\set{u}}{u \in \U}}, \Cup)$.
 	Let $C_n$ be a safe set-circuit over $(\Mp{X}{\set{0,1}}, \Lambda_X)$ computing $P_n$ of size $O(n)$.
 	Let $T_n := S(f(C_n))$. Since $\Cup$ is always defined, $f(C_n)$ is trivially safe. Moreover, it has size $|C_n| = O(n)$, and $T_n$ consists of the sets $\setcond{a_{x,1}}{x \in S}$ for $S$ as in the definition of $P_n$, so $f^{-1}(T_n) = P_n$ and $|T_n| = |P_n|$. The lower bound follows from Lemma~\ref{lem:DNNF_lb_transfer}, noting that the set of inputs allowed in a set-circuit over $(\allsets{\U}, \Cup)$ does not matter since for any input gate labelled with some $U \in \allsets{\U}$ we can replace it with $\Cup_{x \in U} \set{x}$, while only increasing the size of the circuit by a constant factor.
 \end{proof}

\subsection{Proof of the Rectangle Lower Bound Technique} \label{ap:rect_lower_bound}

We now adapt lower bound techniques that have been successful in knowledge compilation to our more general setting. To do this we assume that we are working with a safe, unambiguous, and $\circ$-disjoint circuit over a commutative semigroupoid. 
 This can be used to obtain lower bounds in more varied settings via the construction of Section~\ref{ap:making-disjoint-construction}. However, we should emphasise that this is only a first step in this direction and that one could hope to obtain similar techniques for other set-circuit subclasses (cf. Remark~\ref{rm:non-cup-disjoint-lb} below). 
 
 So fix a commutative semigroupoid $(\Omega, \circ)$. The key idea used to prove succinctness lower bounds in knowledge compilation is to relate the gates of {\DNNF} circuits to \emph{balanced combinatorial rectangles}, a key concept in communication complexity. We therefore introduce a version of this notion suitable for our more general setting.

So let $R \subseteq \Omega$.  Then we say that $R$ is a \emph{$\circ$-rectangle} if there exists $A, B \subseteq \Omega \cup \set{e}$ such that
	\[
	R = A \circ B := \{x \circ y \, \mid \, x \in A, y \in B\}.
	\]
	where $e$ is a fresh identity element, i.e. $e \not \in \Omega$ and $e \circ a = a = a \circ e$ for all $ a \in \Omega \cup \set{e}$.  
	We say that $(A,B)$ is a \emph{ rectangular witness for $R$}. If $|A| , |B| \in [|R|^{1/3}, |R|^{2/3}]$, then we say that $R$ is a \emph{balanced $\circ$-rectangle} and that $(A,B)$ is a \emph{balanced rectangle witness for $R$}. We have to add in the identity element $e$ for technical reasons in the proof. 

Given $S \subseteq \Omega$ we say that a set $\{R_i\}_{i\in [\alpha]}$ with each $R_i \subseteq \Omega$ is a \emph{$\circ$-rectangle cover} for $S$ if $S = \bigcup_{i \in  [\alpha]} R_i$, and each $R_i$ is either a balanced $\circ$-rectangle or has size at most $\sqrt{S(C)}$. 
We say that the cover is \emph{disjoint} if $R_i \cap R_j = \emptyset$ for all $i \neq j$, i.e. if $S$ is the disjoint union of the $R_i$. The idea of the balancedness criteria is that we want $A,B$ to be relatively similar in size. 
It turns out that that we can lower bound the size of a safe, unambiguous, and $\circ$-disjoint circuit $C$ by the size of a balanced disjoint $\circ$-cover for $S(C)$. This idea works for {\dDNNF} circuits -- see \cite[Theorem 6]{DBLP:conf/ijcai/BovaCMS16} -- but we face several technical obstacles so our analysis is more involved.

\begin{theorem} \label{thm: lb_tech} 
	Let $(\Omega, \circ)$ be a commutative semigroupoid and let $C$ be a safe, unambiguous, and $\circ$-disjoint set-circuit over $(\Omega, \circ)$. Then if $S(C)$ is sufficiently big, then it has a $\circ$-rectangle cover of size at most $3|C|$. Moreover, the cover can be taken to be disjoint.
\end{theorem}

From now on we fix a safe, unambiguous, and $\circ$-disjoint set-circuit over a commutative semigroupoid $(\Omega, \circ)$. The idea is we show that the set of outputs which each wire $w$ of $C$ `contributes to' $S(C,w)$ is either small (has size at most $\sqrt{|C|}$) or is a balanced $\circ$-rectangle. Therefore, we can build a $\circ$-rectangle cover for $C$ by iteratively choosing a wire $w$, adding the set $S(C,w)$ to our cover and discarding all certificates using $w$, until no certificates are left.

 An important notion for the proof is that of a certificate of $C$, which we have also used heavily in previous subsections. Note that since $C$ is safe every certificate $T$ of $C$ is a tree and has a unique output which we denote by $x_T$. 
 We let $\cert(C)$ denote the set of certificates of $C$ and note that $S(C) = \bigcup_{T \in \cert(C)} \{x_T\}$. Further, by Lemma~\ref{lem:unambiguous_then_unique_certificates} we know that since $C$ is unambiguous that every element of $S(C)$ has a unique certificate. Recall, that a certificate $T$ of $C$ is a subcircuit of the unfolding of $C$ and so each gate $T$ of $C$ is a copy of some gate in $C$. Since $C$ is 
  $\circ$-disjoint, by a simple top-down induction one can show that each gate of $T$ corresponds to a different gate in $C$. Therefore, we can identify $T$ with a subcircuit of $C$ in a unique way. We do this in the rest of this section, which yields a notion of certificate directly generalising that used in \cite{DBLP:conf/ijcai/BovaCMS16}. We emphasise that this is only possible because $C$ is $\circ$-disjoint.

Now for a wire $w$ of $C$ we let $\cert(C,w)$ be the set of certificates of $C$ containing the wire $w$. We then let $S(C,w) := \bigcup_{T \in \cert(C,w)} \set{x_T}$. Intuitively this set contains all those elements of $S(C)$ that $w$ `contributes' to building. We similarly define $\cert(C,g)$ and $S(C,g)$ where $g$ is a gate of $C$.
An important ingredient in the proof of Theorem~\ref{thm: lb_tech} is the following lemma. 

\begin{lemma} \label{lem: rect}
	Let $C$ be a safe and $\circ$-disjoint set-circuit over $(\Omega, \circ)$ and let $w=(g,p)$ be a wire of $C$. Then there exists a set $A$ such that $(S(C_g), A)$ is a rectangular witness for $S(C,w)$.
\end{lemma}

\begin{proof}
	Let $T \in \cert(C,w)$ be a certificate such that $S(T) = \{x_T\}$.  Let $y_T = S(T_g)$, i.e. the unique output of the subcircuit of $T$ rooted at $g$. Then clearly $x_T = y_T \circ z$ for some $z \in \Omega \cup \set{e}$, since $x_T$ is the unique output of $T$ and by the definition of a certificate. Recall, that $e$ is a fresh identity element that we add to $\Omega$. In fact, we can choose $z$ in a canonical way that reflects the computation that actually takes place in $T$. For this we take $T$ and replace the subcircuit $T_g$ with a single input gate labelled with $e$. Let $z_T$ be the output of this circuit. Then since $\circ$ is commutative we clearly have that $x_T = y_T \circ z_T$.  
	
	By definition $S(C_g) = \setcond{ y_T}{T \in \cert(C,w)}$. Let $A = \{z_T \, \mid \, T \in \cert(C,w)\}$. Then $x_T = y_T \circ z_T \in S(C_g) \circ A$ for every $T \in \cert(C,w)$. Therefore, $S(C,w) \subseteq  S(C_g) \circ A$. For the reverse inclusion, let $y \in S(C_g), z\in A$. Then it is enough to show that $y \circ z \in S(C,w)$. By construction $y = y_T$ and $z=z_{T'}$ for some 
	 $T, T' \in \cert(C,w)$. Now consider the circuit $\hat{T}$ formed from $T'$ by replacing $T'_g$ with $T_g$. 
	 Then this is by definition in $\cert(C,w)$. Then $y_{\hat{T}} = y_T = y$ and $z_{\hat{T}} = z_{T'} = z$. Therefore, $S(\hat{T}) = \{y \circ z\} \subseteq S(C,w)$ which completes the proof.
\end{proof}

The same proof also works for $S(C,g)$.

\begin{lemma} \label{cor: rect}
	Let $C$ be a safe and $\circ$-disjoint set-circuit over $(\Omega,\circ)$ and let $g$ be a gate of $C$. Then there exists a set $A$ such that $(S(C_g), A)$ is a rectangular witness for $S(C, g)$.
\end{lemma}

To ensure that the final cover we obtain is disjoint, we need to apply the above lemma not only to $\cert(C)$ but also to `well-behaved' subsets of it. To this end, we call a set $\mathcal{T} \subseteq \cert(C)$ of certificates \emph{swap-closed} if whenever $T, T' \in \mathcal{T}$ both contain some gate $g$, the certificate obtained from $T'$ by replacing $T'_g$ with $T_g$ is also in $\mathcal{T}$. The proof of Lemma~\ref{lem: rect} shows that $\cert(C)$ is swap-closed. For a swap-closed $\mathcal{T}$ we define $S(\mathcal{T})$, $S(\mathcal{T},y)$ and $S(\mathcal{T}_g)$ exactly as $S(C)$, $S(C,y)$ and $S(C_g)$, but only using the certificates in $\mathcal{T}$. Lemmas~\ref{lem: rect} and \ref{cor: rect} hold with $\cert(C)$ replaced by $\mathcal{T}$, since the only properties of $\cert(C)$ that are used of $\cert(C)$ in the proofs are that it is swap-closed. Theorem~\ref{thm: lb_tech} is easy to obtain from the following technical lemma. 

\begin{lemma} \label{lem: balance}
	Let $C$ be a safe, unambiguous, and $\circ$-disjoint set-circuit over $(\Omega, \circ)$. Let $\mathcal{T} \subseteq \cert(C)$ be swap-closed with $|S(\mathcal{T})| \ge 2$. Then for every certificate $T \in \mathcal{T}$ at least one of the following holds.
	\begin{enumerate}
		\item There exists a gate $g$ in $T$ such that $|S(\mathcal{T},g)|^{1/3} \le |S(\mathcal{T}_g)| \le |S(\mathcal{T},g)|^{2/3}$.
		\item There exists a wire $w=(u,g)$ in $T$ such that $|S(\mathcal{T},w)|^{1/3} \le |S(\mathcal{T}_u)| \le |S(\mathcal{T},w)|^{2/3}$.
		\item There exists a wire $w$ in $T$ such that $|S(\mathcal{T},w)| \le \sqrt{|S(\mathcal{T})|}$.
	\end{enumerate}
\end{lemma}

Before proving this lemma we show how it implies Theorem~\ref{thm: lb_tech}.

\begin{proof}[Proof of Theorem~\ref{thm: lb_tech}]
 Let $\mathcal{T}_1 = \cert(C)$. For $i \ge 1$, as long as $\mathcal{T}_i$ is non-empty, we pick a certificate $T \in \mathcal{T}_i$ and a gate/wire $y_i$ of $T$ as follows. If $|S(\mathcal{T}_i)| \ge 2$ then $y_i$ is a witness for $T$ given by Lemma~\ref{lem: balance} applied to $\mathcal{T}_i$. Otherwise $\mathcal{T}_i = \{T\}$ since every output has a unique certificate, and we let $y_i$ be any gate/wire of $T$. In both cases, we add $R_i := S(\mathcal{T}_i, y_i)$ to our cover and let $\mathcal{T}_{i+1} := \setcond{T' \in \mathcal{T}_i}{y_i \not \in T'}$. Since, at each stage we delete at least one certificate from our set the process must terminate. Moreover, at each stage we pick a new gate/wire $y_i$, so this termination happens in at most $3|C|$ rounds. This follows recalling that $|C|$ is defined to be the number of gates in $C$ and as the number of wires in $C$ is at most two times the number of gates (since set-circuits have fan-in two).

Towards showing that this process produces a $\circ$-disjoint cover, we first show that every $\mathcal{T}_i$ is swap-closed. This follows by an easy induction. In detail, suppose $\mathcal{T}_i$ is swap closed, let $T, T' \in \mathcal{T}_{i+1}$ both containing some gate $g$, and let $\hat{T}$ be obtained by replacing $T_g$ with $T'_g$. Then since $\mathcal{T}_i$ is swap-closed we have that $\hat{T} \in \mathcal{T}_i$. Moreover, every gate/wire in $\hat{T}$ occurs in either $T$ or $T'$, so $\hat{T}$ does not contain $y_i$. Therefore, $\hat{T} \in \mathcal{T}_{i+1}$, which implies this set is swap-closed.

Therefore by applying Lemmas~\ref{lem: rect}, \ref{cor: rect} and~\ref{lem: balance} to $\mathcal{T}_i$, we obtain that each $R_i$ 
is either a balanced $\circ$-rectangle or has size at most $\sqrt{|S(C)|}$.  Moreover, we  clearly have a cover of $S(C)$ as each certificate is removed in some iteration. Finally, the $R_i$ are pairwise disjoint. To see this suppose that $x \in R_i$. By definition the unique certificate $T$ of $x$ must contain $y_i$. Therefore, $T \not\in \mathcal{T}_j$ for any $j>i$. So for all such $j$ we have that $x \not \in S(\mathcal{T}_j,y_j) = R_j$. Also by construction, $x \not \in R_j$ for any $j<i$, so $R_i$ is the unique set in the cover containing $x$.
\end{proof}

It remains to prove the technical lemma.

\begin{proof}[Proof of Lemma~\ref{lem: balance}]
	Let $T \in \mathcal{T}$ be a certificate of $C$. Recall, that since $C$ is $\circ$-disjoint we identify $T$ with a subcircuit of $C$ whose underlying graph is a tree. We perform a top down traversal in $T$ until we find a witness for the lemma. 
	For a gate $g$ and a wire $w=(u,g)$, we let $A_g$ and $A_w$ be the sets given by Lemmas~\ref{cor: rect} and~\ref{lem: rect} applied to $\mathcal{T}$, so that $S(\mathcal{T},g) = S(\mathcal{T}_g) \circ A_g$ and $S(\mathcal{T},w) = S(\mathcal{T}_u) \circ A_w$. Since $C$ is unambiguous, we have that
	$|S(\mathcal{T},g)| = |S(\mathcal{T}_g)|\cdot |A_g|$ and $|S(\mathcal{T},w)| = |S(\mathcal{T}_u)|\cdot |A_w|$.
	We maintain the invariant that until the witness is found, if the current node in the traversal is $g$ then $|S(\mathcal{T}_g)| > |S(\mathcal{T},g)|^{2/3}$. Equivalently, we maintain that $|S(\mathcal{T}_g)| > |A_g|^2$.

	For the output gate of the circuit $s$, $|S(\mathcal{T}_s)| = |S(\mathcal{T},s)| \ge 2$; so the invariant holds.
	So suppose the current node is $g$ and (inductively) that the invariant holds at $g$. Note that if $g$ is an input gate then $|S(\mathcal{T}_g)| \le |A_g|^2$, so $g$ cannot satisfy the invariant. Therefore, the traversal must terminate before we reach an input gate and it suffices to consider the cases where $g$ is a $\cup$- or $\circ$-gate. For this we need to carry out a case analysis, which is conceptually simple but due to the large number of cases technically annoying.

	The following two claims will be helpful.	
	First, observe that $|S(\mathcal{T}_g)| \cdot |A_g| = |S(\mathcal{T},g)| \le |S(\mathcal{T})|$ and $|S(\mathcal{T}_g)| > |A_g|^2$, so  $|A_g| < |S(\mathcal{T})|^{1/3}$. Secondly, let $w=(u,g)$ be a wire in $T$ such that $|S(\mathcal{T}_u)| > |A_w|^2$ and $|S(\mathcal{T}_u)| \le |A_u|^2$. 
	Then case (1) or case (3) holds. Indeed, if $|A_u| \le |S(\mathcal{T}_u)|^2$ then $|S(\mathcal{T}_u)|$ and $|A_u|$ satisfy both balance inequalities, so $u$ is as in case (1). Otherwise $|A_u| > |S(\mathcal{T}_u)|^2$, so $|S(\mathcal{T}_u)|^3 < |S(\mathcal{T}_u)| \cdot |A_u| = |S(\mathcal{T},u)| \le |S(\mathcal{T})|$. Together with $|A_w| < |S(\mathcal{T}_u)|^{1/2}$ this gives $|S(\mathcal{T},w)| = |S(\mathcal{T}_u)| \cdot |A_w| < |S(\mathcal{T}_u)|^{3/2} < \sqrt{|S(\mathcal{T})|}$, which is case (3). We call this  second observation $(\ast)$.

	Now let $g$ be a $\cup$-gate. Then $g$ has a unique child $u$ in $T$. Let $w$ be the wire $(u,g)$. If $|S(\mathcal{T}_u)| > |A_u|^2$, then the invariant holds at $u$ and we continue the traversal there. So suppose $|S(\mathcal{T}_u)| \le |A_u|^2$. Since $g$ is a $\cup$-gate we have $A_w = A_g$, so $|S(\mathcal{T},w)| = |S(\mathcal{T}_u)| \cdot |A_g|$. We now distinguish cases based on $|A_g| = |A_w|$.
	\begin{itemize}
		\item If $|A_g| > |S(\mathcal{T}_u)|^2$, then $|S(\mathcal{T},w)| = |S(\mathcal{T}_u)| \cdot |A_g| < |A_g|^{3/2} < \sqrt{|S(\mathcal{T})|}$, using $|A_g| < |S(\mathcal{T})|^{1/3}$. So (3) holds.
		\item If $|A_g| \le |S(\mathcal{T}_u)|^2$ and $|S(\mathcal{T}_u)| \le |A_g|^2$, then $S(\mathcal{T},w)$ is a balanced rectangle and we are in case (2).
		\item Otherwise, $|S(\mathcal{T}_u)| > |A_g|^2 = |A_w|^2$, and $(\ast)$ applies, so (1) or (3) holds.
	\end{itemize}

	Finally let $g$ be a $\circ$-gate, with children $u$ and $v$ in $T$, such that $|S(\mathcal{T}_u)| \ge |S(\mathcal{T}_v)|$. Let $w=(u,g)$. As before, if $|S(\mathcal{T}_u)| > |A_u|^2$ we continue the traversal from $u$, so suppose $|S(\mathcal{T}_u)| \le |A_u|^2$. Every certificate containing $g$ contains $w$, so $S(\mathcal{T},w) = S(\mathcal{T},g)$, and hence $|S(\mathcal{T}_u)| \cdot |A_w| = |S(\mathcal{T}_g)| \cdot |A_g|$. By $\circ$-unambiguity, $|S(\mathcal{T}_g)| = |S(\mathcal{T}_u)| \cdot |S(\mathcal{T}_v)|$, so $|A_w| = |S(\mathcal{T}_v)| \cdot |A_g|$. Since $|S(\mathcal{T}_g)| \le |S(\mathcal{T}_u)|^2$, the invariant gives $|A_g| < |S(\mathcal{T}_g)|^{1/2} \le |S(\mathcal{T}_u)|$, and therefore $|A_w| < |S(\mathcal{T}_v)| \cdot |S(\mathcal{T}_u)| \le |S(\mathcal{T}_u)|^2$. So if $|S(\mathcal{T}_u)| \le |A_w|^2$ then $S(\mathcal{T},w)$ is a balanced rectangle and we are in case (2). Otherwise $|S(\mathcal{T}_u)| > |A_w|^2$ and $(\ast)$ applies.

	In every case we either find a witness or maintain the invariant at a new gate of $T$. Since the invariant cannot hold at an input gate, the traversal terminates with a witness.
\end{proof}

In fact, the above proof can easily be generalised to allow us to relax the notion of balancedness. Formally, let $(A,B)$ be a rectangular witness for $R$ and $k \ge 2$ be a real number such that $|A|, |B| \in [|R|^{1/(k+1)}, |R|^{k/(k+1)}]$. Then we say that $R$ is a \emph{$k$-balanced rectangle} with \emph{$k$-balanced rectangular witness} $(A,B)$. Note that if $k=2$ we recover the notion of a balanced rectangle. 

\begin{theorem} \label{thm:kbal}
	Let $k \ge 2$, let $(\Omega, \circ)$ be a commutative semigroup and let $C$ be a safe, unambiguous, and $\circ$-disjoint set-circuit over $(\Omega, \circ)$. Then $S(C)$ has a disjoint $\circ$-rectangular cover of size at most $3|C|$, such that every set in the cover is either $k$-balanced or has size at most $|S(C)|^{1/k}$.
\end{theorem}

The proof is essentially the same as that of Theorem~\ref{thm: lb_tech}, using the notion of $k$-balancedness and changing the conditions in the statement of Lemma~\ref{lem: balance} as follows: in cases (1) and (2) we ask for $|S(\mathcal{T},y)|^{1/(k+1)} \le |S(\mathcal{T}_u)| \le |S(\mathcal{T},y)|^{k/(k+1)}$, which is equivalent to $(S(\mathcal{T}_u), A_y)$ being $k$-balanced, and in case (3) we ask for $|S(\mathcal{T},w)| \le |\mathcal{T}|^{1/k}$. In the proof, the invariant becomes $|S(\mathcal{T}_g)| > |A_g|^k$.

\begin{remark} \label{rm:non-cup-disjoint-lb} 
	The reason we need to assume that $C$ is unambiguous is that we need the property that $|S(C,g)| = |S(C_g)| \cdot |A_g|$ for every gate $g$ of $C$. If $C$ is either not $\circ$-unambiguous or not $\cup$-unambiguous we will not always have this equality. The reason we need to assume $\circ$-disjointness is that we require that every certificate of $C$ can be seen as a subcircuit of $C$. In knowledge compilation, there is a similar technique for {\DNNF} circuits: the only difference is that the rectangles in the cover do not overlap. We do not get a similar result when we remove the $\cup$-disjoint requirement. We leave the task of finding a suitable lower bound technique for such circuits to future work.
\end{remark}

\subsection{An Example of the Rectangle Lower Bound Technique} \label{ap:toy-example-rectangle-lower-bound}

We now give an example of how to apply the above lower bound technique as a proof of concept. We do this for $(\mathbb{N}, \cdot)$, the set of natural numbers under multiplication. Note that we can also use our technique in the setting of knowledge compilation or factorised databases, i.e. on set-circuits over $(\Mp{A}{B},\bowtie)$. Since existing techniques balance rectangles in a different way, this actually gives a new version of the technique in these areas. We choose to present an example in a different semigroupoid to emphasise that the technique is more widely applicable than existing ones, but observe that it can also be used to e.g. obtain simpler proofs of existing results in factorised databases such as \cite[Theorem 7]{DBLP:conf/icalp/BerkholzV23}, by using similar arguments to the example below.

So let $G = (V,E)$ by an $n$-vertex graph. Then we construct a set $S_G \subseteq \N$ as follows. We identify the vertices of $G$ with first $n$ prime numbers $p_1, \dots, p_n$. Then we define $S_G:= \setcond{p \cdot q}{\set{p,q}\in E}$. 
Let $C$ be a safe, unambiguous, $\circ$-disjoint set-circuit over $(\mathbb{N}, \cdot)$ computing $S_G$. Then we prove a lower bound on $|C|$ in terms of the size of the largest complete bipartite subgraph of $G$.

So let $R = A \circ B$ be a balanced $\cdot$-rectangle with $R \subseteq S_G$. Suppose that there is some $n \in A$ which is not a prime number and greater than one and that $|B|>1$. Then $B$ contains some $m >1$ and so $nm \in S_G$. But $nm$ has at least three prime factors, a contradiction to the definition of $S$. If $|B| = 1$ then since $R$ is balanced it follows that $|R| = 1$. Similarly, if $B$ contains a non-prime greater than one then $|R|=1$. Furthermore, if either $A$ or $B$ contains one then the other one does not contain one as one is not in $S_G$. Therefore, if $A$ or $B$ contains one then some prime number $p \in S_G$, which is also a contradiction.

Therefore, we suppose that $A, B$ contain only prime numbers. Moreover, all elements must be amongst the first $n$-primes. If $p \in A$ and $q \in B$ then $p \cdot q \in S_G$. This implies that $\{p,q\} \in E$ by the definition of $S_G$. Therefore, $A \times B$ is in fact a complete bipartite subgraph of $G$.
Suppose that the maximal $\alpha$ such that there is a complete bipartite subgraph of $G$ with both partitions of size $\alpha$. Then it follows that either $|A| < \alpha$ or $|B| < \alpha$. By balancedness, if $|A| < \alpha$, then $|B| < \alpha^2$ and vice versa. 

It follows that every set in a balanced rectangle cover for $S_G$ has size at most $\max\set{\alpha^3, \sqrt{|S_G|}}$. So if $\alpha^3 \leq \sqrt{|S_G|}$ we obtain a $\Omega(\sqrt{|S_G|})$ lower bound on $C$. Note, that there are graphs where $|S_G| = \Theta(n^2)$ and $\alpha = O(\log(n))$, see e.g. \cite[Lemma 8]{DBLP:conf/icalp/BerkholzV23}. So in this case we get a $\Omega(n)$ lower bound for a set of size $\Theta(n^2)$. Moreover, by instead applying Theorem~\ref{thm:kbal} for sufficiently large $k$ we in fact obtain an almost-tight $\Omega(n^{2-\varepsilon})$ lower bound for all $\epsilon>0$.

\subsection{\texorpdfstring{Relating Safe $\circ$-unambiguous Circuits to $\circ$-Disjoint Ones}{Relating Safe product-unambiguous Circuits to product-Disjoint Ones}} \label{ap:making-disjoint-construction}

		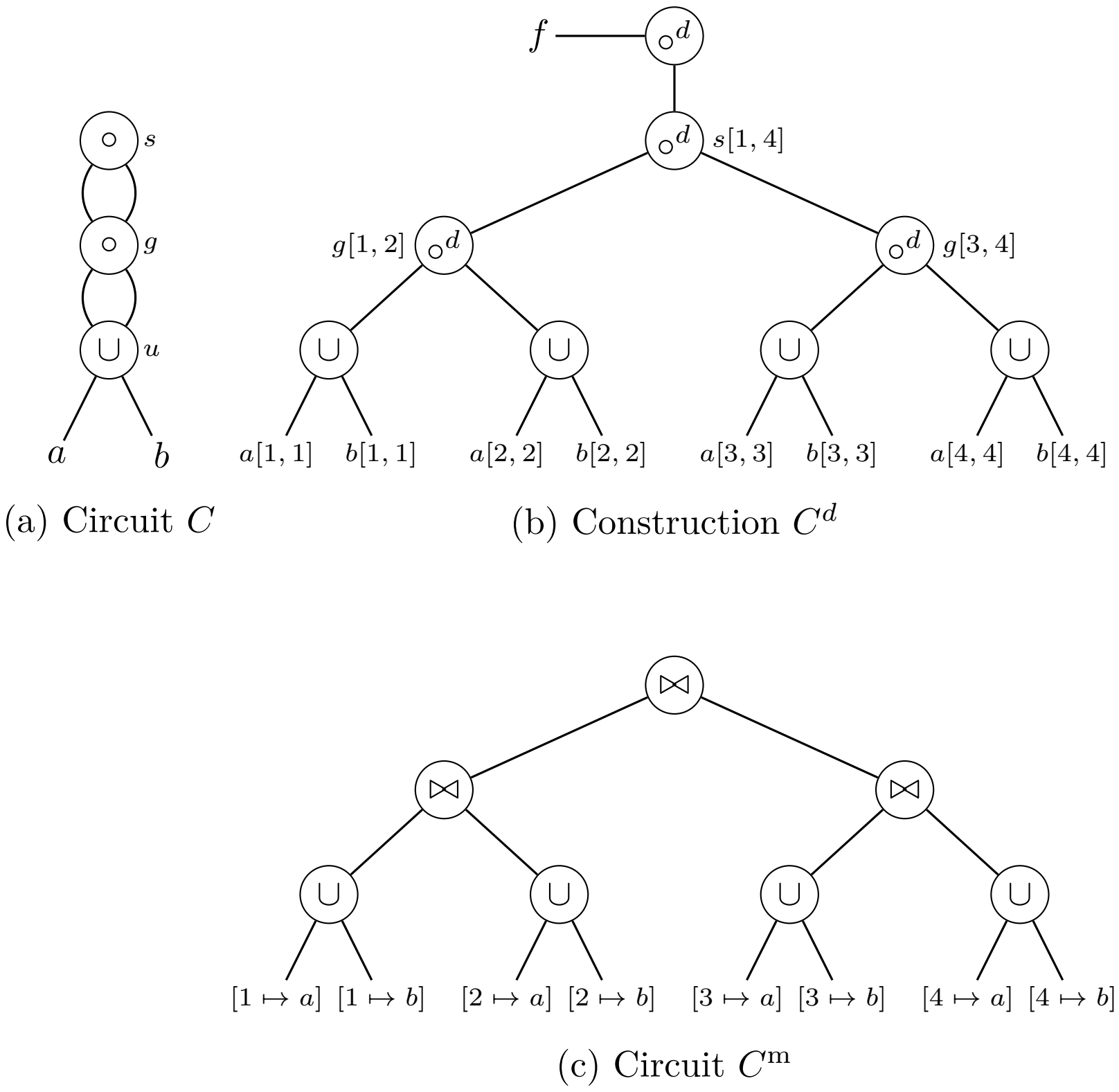
\begin{figure}[!t]
		\centering
		\begin{tikzpicture}[
			gate/.style={
				circle, draw, minimum size=5.5mm,
				inner sep=0pt
			},
			inp/.style={inner sep=1.5pt},
			leaf/.style={inner sep=1.5pt, font=\scriptsize},
			lab/.style={font=\scriptsize, inner sep=1pt},
			wire/.style={semithick}
			]
			
			\begin{scope}
				\node[inp]  (a)  at (-0.5,0) {$a$};
				\node[inp]  (b)  at ( 0.5,0) {$b$};
				\node[gate] (u)  at (0,1) {$\cup$};
				\node[gate] (g)  at (0,2) {$\circ$};
				\node[gate] (r)  at (0,3) {$\circ$};
				
				\draw[wire] (a) -- (u);
				\draw[wire] (b) -- (u);
				\draw[wire] (u) to[bend left=35] (g);
				\draw[wire] (u) to[bend right=35] (g);
				\draw[wire] (g) to[bend left=35] (r);
				\draw[wire] (g) to[bend right=35] (r);
				
				\node[lab, anchor=west] at (r.east) {$s$};
				\node[lab, anchor=west] at (g.east) {$g$};
				\node[lab, anchor=west] at (u.east) {$u$};
				
				\node at (0,-0.65) {(a) Circuit $C$};
			\end{scope}
			
			\begin{scope}[xshift=5.4cm]
				\foreach \i/\x in {
					1/-3.3, 2/-1.1, 3/1.1, 4/3.3
				}{
					\node[leaf] (a\i) at (\x-0.5,0) {$a[\i,\i]$};
					\node[leaf] (b\i) at (\x+0.5,0) {$b[\i,\i]$};
					\node[gate] (u\i) at (\x,1) {$\cup$};
					
					\draw[wire] (a\i) -- (u\i);
					\draw[wire] (b\i) -- (u\i);
				}
				
				\node[gate] (g1) at (-2.2,2) {$\circ^d$};
				\node[gate] (g3) at ( 2.2,2) {$\circ^d$};
				\node[gate] (r)  at ( 0,3) {$\circ^d$};
				\node[gate] (t)  at ( 0,4) {$\circ^d$};
				\node[inp]  (f)  at (-1.3,4) {$f$};
				
				\node[lab, anchor=east] at ([xshift=-1pt]g1.west) {$g[1,2]$};
				\node[lab, anchor=west] at ([xshift=1pt]g3.east) {$g[3,4]$};
				\node[lab, anchor=west] at ([xshift=1pt]r.east) {$s[1,4]$};
				
				\draw[wire] (u1) -- (g1);
				\draw[wire] (u2) -- (g1);
				\draw[wire] (u3) -- (g3);
				\draw[wire] (u4) -- (g3);
				\draw[wire] (g1) -- (r);
				\draw[wire] (g3) -- (r);
				\draw[wire] (r) -- (t);
				\draw[wire] (f) -- (t);
				
				\node at (0,-0.65) {(b) Construction $C^d$};
			\end{scope}
			
			\begin{scope}[xshift=5.4cm, yshift=-5.2cm]
				\foreach \i/\x in {
					1/-3.3, 2/-1.1, 3/1.1, 4/3.3
				}{
					\node[leaf] (a\i) at (\x-0.5,0) {$[\i \mapsto a]$};
					\node[leaf] (b\i) at (\x+0.5,0) {$[\i \mapsto b]$};
					\node[gate] (u\i) at (\x,1) {$\cup$};
					
					\draw[wire] (a\i) -- (u\i);
					\draw[wire] (b\i) -- (u\i);
				}
				
				\node[gate] (g1) at (-2.2,2) {$\bowtie$};
				\node[gate] (g3) at ( 2.2,2) {$\bowtie$};
				\node[gate] (r)  at ( 0,3) {$\bowtie$};
				
				\draw[wire] (u1) -- (g1);
				\draw[wire] (u2) -- (g1);
				\draw[wire] (u3) -- (g3);
				\draw[wire] (u4) -- (g3);
				\draw[wire] (g1) -- (r);
				\draw[wire] (g3) -- (r);
				
				\node at (0,-0.65) {(c) Circuit $C^{\mathrm{m}}$};
			\end{scope}
			
		\end{tikzpicture}
		\caption{A set-circuit $C$ over $(\{a,b\}^{\ast},\cdot)$, its image $C^d$ under the construction
			of this subsection, and the corresponding circuit over the semigroupoid of mappings
			$(\cM_{\mathbb{N} \to \{a,b\}}, \bowtie)$, where the word $w=w_1\cdots w_4$ is identified with the mapping
			$[1 \mapsto w_1, \dots, 4 \mapsto w_4]$. In (b), gates $g[i,j]$ whose circuit $C^d(g[i,j])$ is empty
			are omitted, as are gates that are not connected to the output,
			and $\cup$-gates with a single child are contracted.
			Every $\circ^d$-gate combines elements whose intervals are adjacent.}
		\label{fig:disjoint-construction}
	\end{figure}

			In Appendix~\ref{ap:rect_lower_bound}, we provided a lower bound technique on safe unambiguous $\circ$-disjoint set-circuits over commutative semigroupoids. However, as we have seen, from an algorithmic point of view it may sometimes be more natural to work with safe unambiguous set-circuits which are not necessarily $\circ$-disjoint. Moreover, we sometimes want to work with non-commutative semigroupoids.
			
			To get around this mismatch we will now provide a construction which given a set-circuit over a semigroupoid $(\Omega, \circ)$, produces a related $\circ$-disjoint circuit over a related commutative semigroupoid.  This generalises a construction of Mengel and Vinall-Smeeth for converting a CFG for a fixed length finite language into a {\DNNF} \cite{DBLP:journals/pacmmod/MengelV25}.

			This works as follows. Let  $(\Omega, \circ)$ be a semigroupoid. We will define 
			$(\Omega^d, \circ^d)$, which intuitively operates on partial derivations of elements of $\Omega$.
			First, 
			\[
			\Omega^{d}:= \Omega \cup \setcond{(x[i,j])}{x \in \Omega, \, i,j \text{ are integers such that,} 1\le i \le j} \cup \{f\},
			\]
			where $f \not \in \Omega$. The elements of $\Omega$ correspond to complete derivations and $f$ plays a special role that intuitively allows us to mark derivations as complete.The other elements of $\Omega^d$ encode partial derivations, via an 
 an element of $\Omega$ along with an interval.
			We may then only combine such elements if there intervals `fit' together. That is on such elements:
			\begin{align*}
				x[i,j] \circ^d x'[i',j'] =
				\begin{cases}
					(x \circ x')[i,j'] & i' = j+1 \\
					(x' \circ x)[i',j]  & i = j'+1 \\
					\text{undefined}    & \text{otherwise.} 
				\end{cases}
			\end{align*}
			Moreover, for all $x[1,j] \in \Omega^d$ we have that $f \circ^d x[1,j] = x[1,j] \circ^d f = x$ if $i=1$. Every other product under $\circ^d$ is undefined. 

			Note that $\circ^d$ is commutative even if $\circ$ is not. There is a slight technical issue since $\circ^d$ is not associative. For example $[x_1[2,2] \circ^d x_2[4,4]] \circ^d x_3[3,3]$ is not defined as $x_1[2,2] \circ^d x_2, [4,4]$ is not defined. However, $x_1 [2,2] \circ^d [x_2[4,4] \circ^d x_3[3,3]] = (x_1 \circ x_3 \circ x_2)[2,4]$. We do always have associativity when all products are defined, i.e. for all $x,y, z \in \Omega^d$ we have $(x \circ^d y) \circ^d z = x \circ^d (y \circ^d z)$ if both sides of the equation are defined. Therefore, even though $(\Omega^d, \circ^d)$ is technically not a semigroupoid, we do not `notice this' if we only work with safe set-circuits. In particular, we (slightly informally) speak of safe set-circuits over $(\Omega^d, \circ^d)$.
			Moreover, the lower bound technique of Appendix~\ref{ap:rect_lower_bound} still applies to unambiguous, safe and $\circ$-disjoint set-circuits over $(\Omega^d, \circ^d)$.
				
			To define our transformation of safe set-circuits over $(\Omega, \circ)$ to safe set-circuits over $(\Omega^d, \circ^d)$ we need the notion of the \emph{derivation length} $D(C)$ of a set-circuit $C$, which is just equal to the number of input gates in the largest certificate of $C$. 
			So let $n = D(C)$. We use this idea to define a set-circuit $C^d$ over $(\Omega^d, \circ^d)$, by going bottom up in $C$. Formally, for each gate in $g$ we define for each $1 \le i \le j \le n$. a set-circuit $C^d(g[i,j])$ over $(\Omega^d, \circ^d)$ with output gate $g[i,j]$ as follows.

			\begin{itemize} 
			\item  If $g$ is an input gate of $C$ labelled with $x$, then $C^d(g[i,j])$ is empty if $i \neq j$. If $i = j$, the circuit consists of a single input gate labelled with $x[i,i]$.
			\item If $g$ is a $\cup$-gate then 
			\[
			C^d(g[i,j]) = g_{\ell}[i,j] \cup g_r[i,j]
			\]
			\item If $g$ is a $\circ$-gate then 
			\[
			C^d(g[i,j]) = \bigcup_{k=i}^{j-1} g_{\ell}[i,k] \circ^d g_r[k+1,j].
			\]
		\end{itemize}

		Finally, we form $C^d$ as $f \circ^d \bigcup_{j=1}^n s[1,j]$ such that $s$ is the output gate of $C$. We now observe the properties of our construction.

		\begin{lemma}

			Let $C$ be a set-circuit over $(\Omega,\circ)$. Then $C^d$ is a set-circuit over $(\Omega^d, \circ^d)$ such that 
			\begin{enumerate}
				\item $S(C) = S(C^d)$,
				\item $|C^d| = O(|C| \cdot D(C)^3)$,
				\item $C^d$ is $\circ^d$-disjoint,
				\item if $C$ is safe then so is $C^d$, and
				\item if $C$ is unambiguous then so is $C^d$,
			\end{enumerate}
		\end{lemma}

		\begin{proof} 
		Let $n := D(C)$.
		 (1) follows by showing via a bottom up induction on the circuit that for all $g$ a gate of $C$ and $1\leq i,j \leq n$ that $S(g[i,j])$ contains exactly those $x[i,j] \in \Omega^d$, such that there is a certificate $T$ in $C_g$ with $S(T) = x$, such that $T$ has exactly $j-i+1$ leaves. This implies (1), since every certificate in $C$ contains the output gate $s$ and has at leave $n$ leaves (by the definition of derivation length). It is also easy to prove (5) from this characterisation of $S(g[i,j])$, by another bottom-up induction on the circuit. For (2) observe that we have at most $|C| \cdot D(C)^2$ gates of the form $g[i,j]$. Moreover, we also have additional union gate, at most $D(C)$ for each $g[i,j]$. Therefore, (2) follows. (3) is immediate and (4) also follows directly from the construction. 
		\end{proof}
		
		Therefore, to prove lower bounds against safe unambiguous set-circuits over $(\Omega, \circ)$ it suffices to prove lower bounds against safe unambiguous and $\circ$-disjoint circuits over $(\Omega^d, \circ^d)$. This in turn can be done via the technique of Appendix~\ref{ap:rect_lower_bound}.

		\begin{example}
			Consider the semigroup of words $(\{a,b\}^{\ast}, \cdot)$ and the set-circuit $C$ of Figure~\ref{fig:disjoint-construction}(a), we have seen this example before e.g. in Figure~\ref{fig:certificate-traversal}. Observe, that $S(C)$ is the set of all words of length four. Moreover, $C$ is not $\circ$-disjoint. We show in Figure~\ref{fig:disjoint-construction}(b), the circuit $C^d$ over the semigroup $((\{a,b\}^{\ast})^d, \cdot^d)$. This is now a $\circ^d$-disjoint circuit over a commutative semigroup.
			
			Note that since every derivation in $C$ has length $4$, the final computation with $f$ does not really do anything: we could instead just identify the element $x[1,4]$ with $x$ for all $x \in \{a,b\}^{\ast}$. Then removing this $f$, note that $C^d$ is isomorphic to a safe and $\circ$-disjoint set-circuit over $(\cM_{\mathbb{N} \to \{a,b\}}, \bowtie~)$. This is exactly the construction Mengel and Vinall-Smeeth used to prove lower bounds on unambiguous context-free grammars~\cite{DBLP:journals/pacmmod/MengelV25}. That is they first applied this construction to show that any unambiguous context free grammar accepting a certain language $L_n$, can be converted to a {\dDNNF} circuit of a specific form computing a related set of function $f(L_n)$. Then by proving lower bounds on {\dDNNF} circuits from this subclass computing $f(L_n)$, they were able to obtain lower bounds on unambiguous context free grammars accepting $L_n$. We leave the task of finding further applications of this construction to future work.
		\end{example}